\documentclass[twocolumn]{aastex631}
\usepackage{amsmath}
\usepackage{wrapfig}
\usepackage{float}
\usepackage{enumitem}
\usepackage{graphicx}
\usepackage{booktabs}
\usepackage{threeparttable}

\begin{document}

\title{Old But Fast: Rapidly Rotating M Dwarfs in Wide Binaries with a White Dwarf}

 \author[0009-0009-1538-8136]{Rekha Mahadevan}
 \correspondingauthor{rekha.mahadevan@tufts.edu}
 \affiliation{Department of Physics \& Astronomy, Tufts Astronomy, 574 Boston Avenue, Medford, MA, USA}

\author[0000-0002-7595-6360]{David V. Martin}
\affiliation{Department of Physics \& Astronomy, Tufts Astronomy, 574 Boston Avenue, Medford, MA, USA}

 \author[0000-0001-9659-5499]{Viviane Kuss}
 \affiliation{Department of Physics \& Astronomy, Tufts Astronomy, 574 Boston Avenue, Medford, MA, USA}

  \author[0009-0009-4283-3311]{Kesha Patel}
 \affiliation{Department of Physics \& Astronomy, Tufts Astronomy, 574 Boston Avenue, Medford, MA, USA}

  \author[0009-0005-3755-0326]{Dake LaSala}
 \affiliation{Department of Physics \& Astronomy, Tufts Astronomy, 574 Boston Avenue, Medford, MA, USA}

  \author[0009-0001-2347-2938]{Mercera Finger}
 \affiliation{Department of Physics \& Astronomy, Tufts Astronomy, 574 Boston Avenue, Medford, MA, USA}






\begin{abstract}

White dwarfs slowly cool over time, leading to a well-studied relationship between the age and temperature. A white dwarf in a wide binary provides an independent total age (cooling age plus progenitor main-sequence lifetime) for its companion, under the ansatz of coeval formation. In this work, we use these independent age estimates to test M dwarf gyrochronology. From the Gaia DR3 wide binary catalog of \citet{ElBadry2021}, we derive WD total ages for 630 M dwarf--white dwarf pairs and search the \textit{TESS} 120s light curves of 359 of them for rotation-induced starspot modulation. Each of 25 detections is vetted for contamination using \textit{TESS} pixel-level analysis and ZTF photometry. A common false positive for a fast rotating single M dwarf is a tidally spun-up M dwarf in a tight binary. We test for binarity using Gaia DR4 epoch astrometry and radial velocities, TESS eclipses, plus a test for over-luminosity and RUWE. We measure strong rotation periods for 17 M dwarfs, falling into two groups. The first group consists of eight M dwarfs that rotate rapidly ($P=0.400-9.134$ d) despite total white dwarf ages of $0.43-6.86$ Gyr; six are single rotators and two reside in intermediate separation binaries (800-1000 days). These eight systems are in tension with current M dwarf spin-down models. The other nine M dwarfs are shown to be in a tight binary, whose  periods reflect tidal synchronization rather than age, making them hierarchical triples with an outer white dwarf. These systems show that white dwarf binaries can test both gyrochronology and tidal theory in the M dwarf regime, where independent ages are scarce. 

\end{abstract}

\noindent

\section{Introduction}

It can be difficult to accurately calculate the age of a star. The gold standard method is to measure the collective age of a star cluster, but most stars are not in a cluster and most clusters are young ($<1$ Gyr) \citep{Soderblom2010, Lada2003}. 
White dwarfs -- the degenerate remnant cores of $< 8M_\odot$ stars -- provide a promising alternate avenue for age calibration. White dwarfs (WDs) cool in a well-understood manner; their present-day luminosity and effective temperature can be used to determine their cooling age \citep{Fontaine2001}. The total age of the WD can therefore be estimated by combining its cooling age with the main-sequence lifetime of its progenitor, with the latter inferred from the progenitor's initial mass using an initial-to-final mass relation (IFMR) \citep{Kalirai2008, Cummings2018}.

Consider a wide stellar binary containing at least one WD. It is assumed that the two stars formed at the same time. Because the large separations (more than 100s of AU) of these systems prevent significant interaction between the components, the two stars are expected to have evolved as effectively isolated stars, and hence the WD provides an independent chronometer for the system \citep{Wegner1981,Kraus2009,Hawkins2020}. The WD can therefore calibrate other age-dating methods, including isochrones \citep{Qiu2021, Barrientos2021}, kinematic ages \citep{Zhao2011, Raddi2022}, the age–activity relation \citep{Silvestri2005, Garces2011, Kiman2021}, and, as in this paper, gyrochronology.

 Gyrochronology is a technique that derives a star's age from its rotation period \citep{skumanich1972}. Over time, the star loses angular momentum through magnetized stellar winds, a process known as magnetic braking \citep{kawaler1988}, producing a relationship between rotation period and age. Traditionally, gyrochronology has been calibrated with respect to star clusters \citep{Barnes2003,Barnes2007,Mamajek2008,GodoyRivera2021,Popinchalk2021}. The advent of high precision, high cadence, space-based photometry led to calibration between gyrochronology and asteroseismology \citep{Angus2015,vanSaders2016}. 
 
 Recently, multiple studies have been conducted to calibrate gyrochronology with respect to white dwarfs in wide binaries. These studies have typically focused on M dwarfs, for several reasons: they are the most common stars in the galaxy, they are popular for exoplanet studies, they exhibit strong starspot modulation signals and asteroseismology does not work for M dwarfs. M dwarfs are also the stars for which conventional age indicators are weakest. They evolve too little on the main sequence for isochrone ages to be meaningful. Few open clusters are both old and near enough for their M dwarf rotation to be measured, and those that are show that spin-down does not proceed smoothly \citep{Curtis2020}. 
 
 \citet{Pass2022} calculated M dwarf rotation rates using ground-based MEarth photometry of M dwarf--WD pairs. They showed that $0.2-0.3M_\odot$ stars remain rapidly rotating ($P_{\rm rot}<10$ days) until $\sim 3$ Gyr before spinning down abruptly at older ages. \citet{Engle2023} built empirical gyrochronological relations for M dwarfs, calibrated against numerous other age-dating techniques, including WDs. \citet{Chiti2024} used long-period ($>10$ days) M dwarf rotation periods cataloged from ZTF. They showed that stars near the fully convective boundary ($\sim 0.35M_\odot$) can rotate up to three times more slowly than slightly cooler stars of the same age. At a given age, the lowest-mass M dwarfs therefore rotate faster.

All of these M dwarf--WD studies leverage the published catalog of bound binary stars by \citet{ElBadry2018} from Gaia DR2 and later \citet{ElBadry2021} from Gaia DR3. The latter catalog contains 17,372 systems containing at least one white dwarf. The vast majority (${\sim}92\%$) of these systems pair a white dwarf with a main sequence companion, with the remaining ${\sim}8\%$ consisting of double white dwarf systems. We too use the DR3 catalog, identifying 9,845 M dwarf--WD systems: 9,096 with an M dwarf primary and 749 with an M dwarf secondary.

In this paper, we discover surprisingly fast rotating M dwarfs in wide binaries with old system ages. The binaries are taken from the \citet{ElBadry2021} catalog. The white dwarf ages come from a combination of the Montreal White Dwarf Database and calculations using \textsc{wdwarfdate} \citep{Kiman2022}. The rotation rates are calculated from periodic starspot modulations that we discover using short cadence (120s) TESS data. 

There are three primary aspects to our spot search. First, we make sure the signal is real through checks of significance and persistence of the signal. Second, we make sure the signal is actually occurring on the M dwarf. TESS has large 21" pixels and hence is susceptible to blended signals from physically unassociated stars. We apply several checks, including per-pixel TESS analysis, searches of known variable star catalogs and analyzing complementary ground-based ZTF photometry, with its tighter 1" pixels. 

Third and finally, even if the signal is real and on the M dwarf, it is possible that it is not a fast rotating single star, but rather a tight tidally locked or even contact binary. We apply several checks, including the Gaia DR4 astrometry and radial velocities, photometric eclipses, and a test for over-luminosity. 

By focusing on TESS photometry, we have high sensitivity to fast rotators ($<13$ days), but cannot identify longer periods since TESS systematics on the timescale of the spacecraft's orbit around the Earth interfere with the spot detection \citep{Hedges2020,Claytor2022,Fetherolf2023}. Ultimately, we identify six suspected single rapidly rotating M dwarfs, two rapidly rotating M dwarfs in inner binaries with orbital periods of ~800-1000 d, six suspected non-eclipsing tight binaries, and three eclipsing binaries.

The remainder of this paper is organized as follows. In Section \ref{sec:samplemethods}, we describe the construction and characterization of our sample. In Section \ref{sec:wdages}, we determine the ages of the white dwarfs using the current white dwarf models implemented in \textsc{wdwarfdate}. We use these models to determine the white dwarf cooling ages, infer progenitor masses through the IFMR, and estimate the corresponding main-sequence lifetimes, which together provide an estimate of the total system age. In Section \ref{sec:search}, we determine the rotation periods of the M dwarf companions. We first constrain the sample to systems with sufficient TESS coverage and then identify candidate rotation periods using Lomb--Scargle periodograms.

In Section \ref{sec:results}, we compare the ages and rotation periods derived from our different methods. We first compare the white dwarf ages with the M dwarf rotation periods to investigate the rotation--age relationship of M dwarfs at ages extending beyond those typically accessible through open cluster studies. Finally, in Section \ref{sec:discussion} we discuss the consistency between these independent age-dating methods and the implications for stellar gyrochronology, as well as important caveats for this work.

\begin{figure*}
    \centering
    \includegraphics[width=\textwidth]{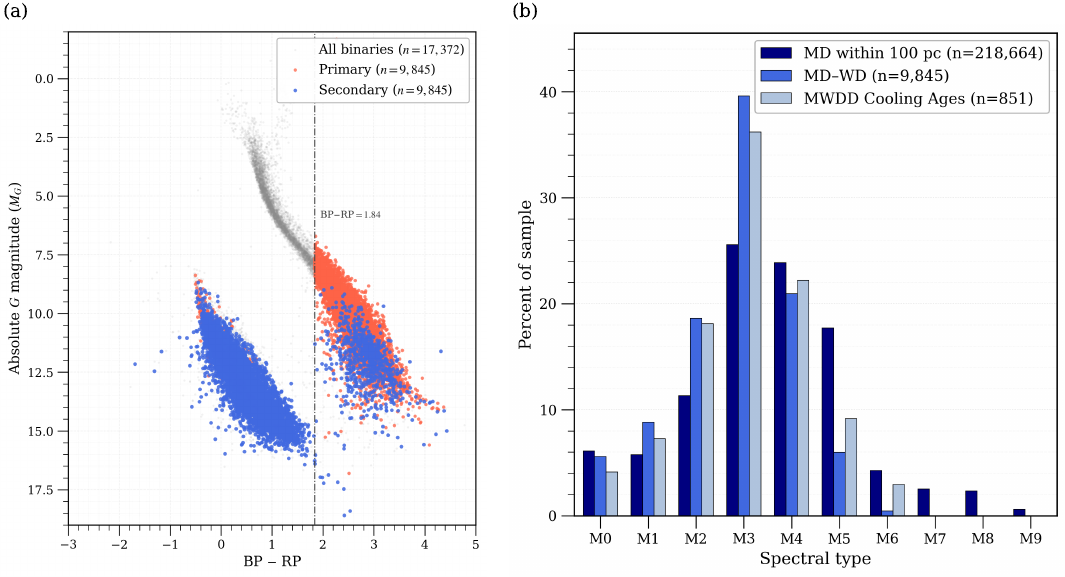}
    \caption{Selection of the M dwarf--white dwarf sample.
    (a) Gaia DR3 HR diagram of the white dwarf binary sample. Gray points show all 17,372 white dwarf binaries in
    the \citet{ElBadry2021} catalog. Colored points mark the 9,845 M dwarf--white dwarf systems, with red
    representing the primary and blue the secondary star of each pair. The dash-dotted vertical line at
    $G_{\rm BP}-G_{\rm RP} = 1.84$ marks the color limit used to select the M dwarf in each pair: the M dwarfs all
    lie redward of this line, while their white dwarf companions are unconstrained.
    (b) Spectral-type distribution of the M dwarfs at successive stages of the sample selection: all M dwarfs
    within 100\,pc in the Gaia Catalogue of Nearby Stars \citep{Smart2021}, based on Gaia EDR3
    \citep{Brown2021}; the M dwarf--white dwarf pairs; and the subset whose white dwarf has an MWDD cooling age.
    Subtypes are assigned from the DR3 $G_{\rm BP}-G_{\rm RP}$ color using \citet{Pecaut2013}.}
    \label{fig:hr_spectype}
\end{figure*}

\section{Sample \& Methods} \label{sec:samplemethods}
Our goal is to identify M dwarfs in wide white dwarf binaries that have both a reliable total age of the white dwarf and a measurable periodic variation of the M dwarf. We begin with a catalog of white dwarf wide binaries from \citet{ElBadry2021}, based on Gaia DR3. We use \citet{Pecaut2013} to define the M dwarf sample based on the Gaia DR3 $G_{\rm BP}-G_{\rm RP}$ color, requiring $G_{\rm BP}-G_{\rm RP}>1.84$. We apply no absolute-magnitude cut; the parent sample is already restricted to white dwarf--main-sequence binaries and contains no red giants that an $M_G$ cut would need to remove. This cut yields 9,845 systems: 9,096 with an M dwarf primary and 749 with an M dwarf secondary (Figure \ref{fig:hr_spectype}).

\subsection{White Dwarf Ages} \label{sec:wdages}

\subsubsection{Cooling Ages} \label{sec:cooling}

The primary focus of this work is on the variability of M dwarfs. To obtain accurate characterizations of the white dwarf companions, we use the Montreal White Dwarf Database (MWDD) \citep{Dufour2017}, which compiles measurements from 227 studies to provide a comprehensive catalog of spectroscopically confirmed white dwarfs. We cross-match our initial sample of 9,845 M dwarf--white dwarf binaries with white dwarfs in the MWDD and retain systems whose white dwarf has a published cooling age. This reduces our sample to 851 systems, corresponding to ${\sim}8.6\%$ of the initial sample. This is such a drastic cut because the MWDD is fairly complete out to 100 pc before a sharp drop off.

Figure~\ref{fig:hr_spectype} shows how the M dwarf spectral type distribution changes at each stage of our sample selection. The 9,845 M dwarfs with white dwarf companions are more sharply peaked at M3 than the overall population of M dwarfs within 100 pc (${\sim}39\%$ vs. ${\sim}26\%$), with a corresponding deficit of M5 and later types. Applying the MWDD cooling age cuts to reach the final 851 systems changes the distribution only modestly, so the sample remains dominated by M2–M4 dwarfs (${\sim}77\%$). The M2–M4 dominance of our study therefore largely reflects the parent M dwarf population and the M dwarf–white dwarf selection, rather than a result itself.

\subsubsection{Progenitor Masses \& Main-Sequence Lifetimes} \label{sec:totalage}

To obtain a full picture of the white dwarf's total age, we need to calculate the duration of the progenitor star's main-sequence lifetime. For this purpose, we use the python package \textsc{wdwarfdate}, which derives a Bayesian age for a white dwarf from its effective temperature ($T_{\rm eff}$) and surface gravity (implemented as $\log{g}$) \citep{Kiman2022}. 

Of our 851 systems, 493 also have published uncertainties on both $T_{\rm eff}$ and $\log g$, which the Bayesian framework of \textsc{wdwarfdate} requires. The remaining 358 lack one or both uncertainties (345 lack both, 12 lack only $\Delta\log g$, and one lacks only $\Delta T_{\rm eff}$). For these we adopt proxy uncertainties based on the white dwarfs with published errors: for each of those stars we compute $\Delta T_{\rm eff}/T_{\rm eff}$ and $\Delta\log g/\log g$, and take the sample means ($\approx1.3\%$ in $T_{\rm eff}$ and $\approx0.55\%$ in $\log g$). We apply these fractional uncertainties only to the missing values, flag every star that uses a proxy, and then treat all 851 white dwarfs as candidates for a main-sequence progenitor age.

We employ the IFMR of \citet{Cummings2018}, the cooling models of \citet{Bedard2020}, and the MIST stellar evolution models \citep{Choi2016, Dotter2016} at solar metallicity without rotation. We obtained total ages for 630 of the 851 white dwarfs. The remaining 221 have masses of $0.25$--$0.53M_\odot$, below the lower limit of the \citet{Cummings2018} IFMR, so no progenitor mass or main-sequence age can be inferred and we retain only their cooling age and final mass. Unlike the cooling-age distribution, which is strongly skewed toward young systems, the total-age distribution is broader and more symmetric, with a median of $5.50$~Gyr, a mean of $5.66$~Gyr, and a range of $0.23$--$12.94$~Gyr.

\subsection{TESS Variability Search}\label{sec:search}

\begin{figure*}[p]
    \centering
    \includegraphics[width=0.92\linewidth]{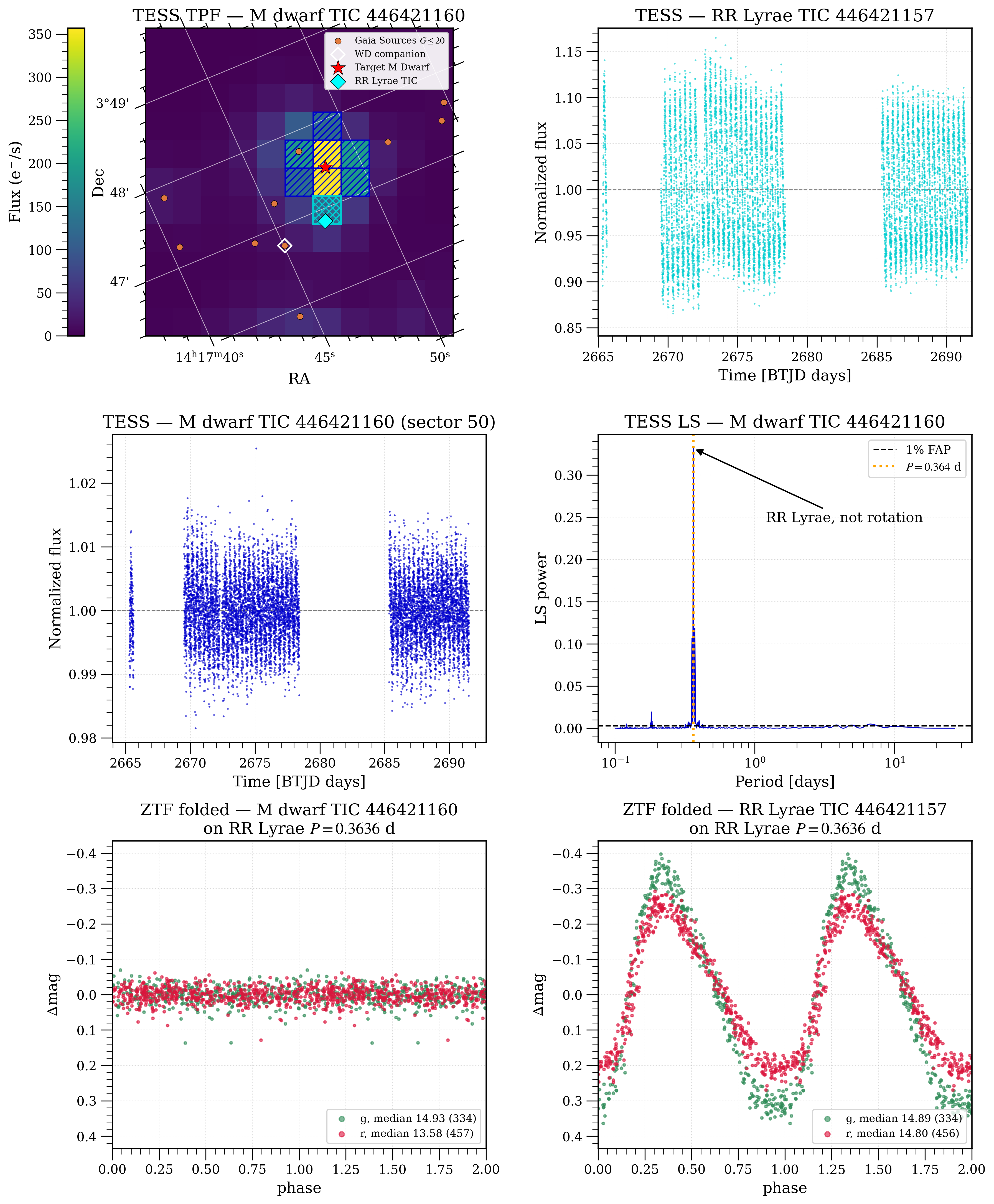}
    \caption{False periodic signal in TESS Sector 50 data of the M dwarf TIC 446421160. (Top left) Target pixel file showing the target (red star), its aperture (blue hatched region), nearby Gaia sources (orange), the white dwarf companion (white diamond), and the RR Lyrae TIC 446421157 (cyan diamond). (Top right) Raw, normalized light curve of a custom aperture mask corresponding to the RR Lyrae location (cyan hatched region). (Middle left) Detrended PDCSAP light curve and (middle right) Lomb–Scargle periodogram, where the 0.364 d peak above the 1\% FAP arises from contamination by the RR Lyrae. (Bottom) ZTF $g$ and $r$ light curves of the M dwarf (left) and RR Lyrae (right), both folded on the RR Lyrae period of 0.3636 d: the M dwarf is flat, while the RR Lyrae recovers the pulse, confirming that the TESS signal originates from the neighbor.}
    \label{fig:crowding1}
\end{figure*}

\begin{figure*}[p]
    \centering
    \includegraphics[width=\textwidth,height=0.88\textheight,keepaspectratio]{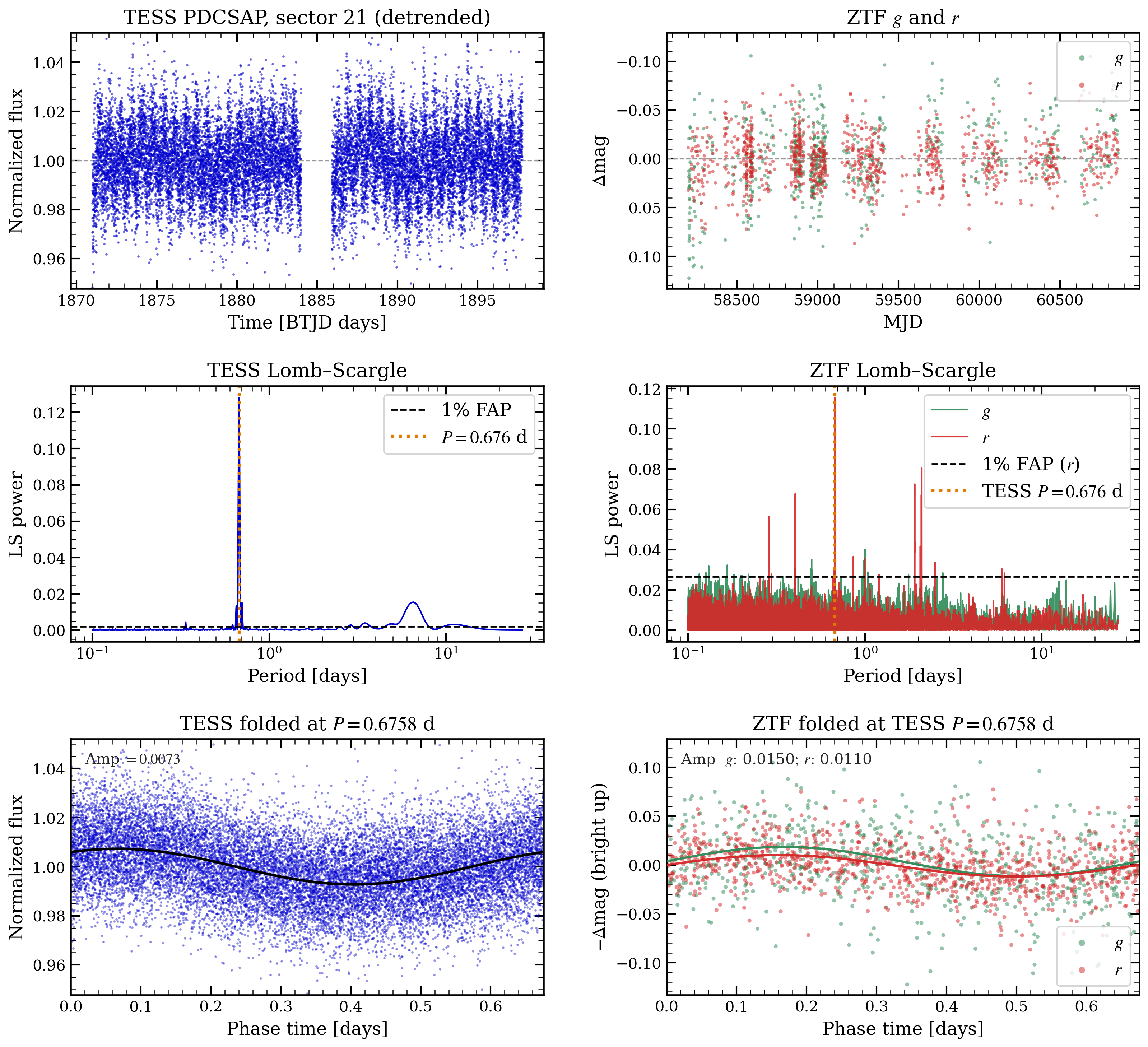}
    \caption{TESS Sector 21 PDCSAP (left) and ZTF $g$, $r$ (right) for TIC 160272538. ZTF $g$ (${\sim}4800$\,\AA) and $r$ (${\sim}6400$\,\AA) are the Zwicky Transient Facility's two optical bandpasses, providing ground-based photometry independent of TESS. Both datasets recover $P=0.676$ d above the 1\% FAP, and both fold cleanly on that period, confirming the signal is on the M dwarf.}
    \label{fig:tessztf}
\end{figure*}

\subsubsection{TESS Photometry}
We base our variability search on \textit{TESS} photometry. For each M dwarf, we use \texttt{lightkurve} \citep{2018ascl.soft12013L} to search for Science Processing Operations Center (SPOC) two-minute (120~s) light curves. We download and stitch all SPOC sectors returned by this search, adopting the Pre-search Data Conditioning Simple Aperture Photometry (PDCSAP) flux, which has been corrected for instrumental systematics while retaining astrophysical variability. Cadences with non-finite flux are removed, sectors are concatenated in time, and the light curve is median-normalized. From the sample of 630 binaries with calculated white dwarf total ages (see Section~\ref{sec:totalage}), 359 have at least one \textit{TESS} SPOC 120~s sector. All 359 continue to the period search. We apply no crowding cut; the origin of each detection is vetted in Section~\ref{sec:vetting}.

A final step to prepare the light curves for a period search is to detrend non-astrophysical signals. We use \textsc{TOFFEE}, a Python package designed to detrend and find flares in \textit{TESS} data \citep{Pratt2026}\footnote{\url{https://github.com/JasonReeves702/TOFFEE}}. We only use \textsc{TOFFEE} for detrending purposes and do not search for flares. \textit{TESS} light curves often contain slow instrumental trends from spacecraft pointing and temperature changes, which can be comparable in size to the variability we search for. \textsc{TOFFEE} flattens each \textit{TESS} orbit separately, rather than fitting a single trend across a full $\sim$27-day sector, since the instrumental trend can change across the mid-sector data-download gap. Using the official \textit{TESS} orbit start and end times, we retain only points that fall inside an orbit, fit a quadratic to flux as a function of time within each orbit, and divide the flux and its uncertainties by that model. A quadratic can follow the smooth spacecraft trend over a $\sim13.7$d orbit, but it is not flexible enough to absorb spot or orbital modulation on shorter timescales. 

\subsubsection{Period Search}\label{sec:periodsearch}

We search each detrended light curve for periodic variability of any origin (spot modulation, ellipsoidal or reflection variation, eclipses, or pulsation). We first use a Lomb--Scargle (LS) periodogram \citep{Lomb1976, Scargle1982} as implemented in \texttt{astropy.timeseries} \citep{2022ApJ...935..167A}, of the stitched multi-sector light curve with the photometric uncertainties used as weights. We search periods between $0.1$ and $27$~d, on a grid uniform in frequency with a step of $\Delta f = 1/(10T)$, where $T$ is the total time baseline of the stitched light curve, and adopt the period of the highest peak. The lower bound lies below the fastest rotation we expect while remaining well above the two-minute cadence. The upper bound is set by the $\sim$27 d length of a single sector, since signals longer than one sector cannot be recovered reliably. This process is repeated for each \textit{TESS} SPOC sector independently.

We count a star as a detection if it passes all of the following tests: (i) the peak in the stitched light curve exceeds the $1\%$ false alarm probability (FAP) level of \citet{Baluev2008}; (ii) in at least half of the sectors long enough to test it (baseline $\geq 1.5P$, with at least two such sectors), the single-sector periodogram peaks above its own $1\%$ FAP level within $10\%$ of the stitched period; and (iii) the stitched periodogram peak is at least 40 times the $1\%$ FAP level. Test (ii) cannot be applied to stars observed in only one \textit{TESS} SPOC sector; for these, we require tests (i) and (iii) only. 

With these methods, we may recover half the true rotation period of a star. This happens for two related reasons. First, a star with two spot groups on opposite hemispheres produces two flux minima per rotation, so the LS periodogram places its strongest peak at half the true period (e.g. AU Mic, \citealt{Gilbert2022}). However, the true period is only recoverable if the two minima differ in depth or shape. The systematics correction applied in the PDCSAP light curves can partially remove this asymmetry, leaving the half-period dominant \citep{Newton2022}. To guard against this, we adopt the doubled period and flag the measurement if the power at twice the candidate period is at least $85\%$ of the peak power. We also flag periods within $2\%$ of a strong peak in the spectral window of the sampling, and periods within $\pm 0.5$~d of 7 or 14~d, where \textit{TESS} orbital systematics tend to concentrate. For the known eclipsing systems in the sample, the eclipses are located from the phase-folded light curve at the orbital period and masked, with a padding of $\sim$15~min added to each cut, before the search is repeated on the remaining out-of-eclipse data. Of the 359 M dwarfs searched, 25 show a significant signal: 18 observed in multiple sectors and 7 in a single sector.

\subsection{Photometric Vetting of the Periodic Signal Source}\label{sec:vetting}

Because the \textit{TESS} pixels are 21'' across and the SPOC apertures span several pixels, a source up to 1'--2' away can produce the detected period. A neighbor varying by tens of percent can dominate the aperture even if it supplies only a few percent of the flux, so a crowding cut cannot exclude this. We therefore apply no universal crowding cut and instead vet each of the 25 stars that pass tests (i)--(iii) for the origin of its signal, first with the \textit{TESS} pixel data and then with ZTF. 

Using up to three sectors of target pixel files, we fit each pixel's light curve with two harmonics of $P$ and map the signal amplitude across the stamp. For each TIC source in the stamp, we model the map as if only that source varied, using a Gaussian approximation to the \textit{TESS} PSF, and compute $d_n$, the fraction of the observed signal power the model fails to explain ($d_n\approx0$ is a good fit, $d_n\approx1$ a poor one). The signal is \emph{on target} if the target has $d_n\leq0.05$ in most sectors and no other source within $21''$ that could supply more than 50\% of the signal also fits; \emph{off target} if the target has $d_n\geq0.15$ in most sectors; and \emph{unresolved} otherwise, typically because a close companion cannot be separated from the target. The five non-target sources with the smallest $d_n$ are
further analyzed via ZTF light curves. 

The Zwicky Transient Facility (ZTF) is a time-domain survey that has imaged the northern sky every two to three nights since 2018, in the $g$ and $r$ bands down to $r\approx20.5$\,mag, using a 47\,deg$^2$ camera on the Palomar 48-inch Samuel Oschin Schmidt telescope \citep{Bellm2019, Masci2019}. We use the ZTF light curves ($g$, and $r$, treated separately) within $3''$ cones centered on the target and on each of those five sources. ZTF's $1''$ pixels and $\sim2''$ seeing resolve the target from most neighbors that are blended in \textit{TESS}, and its multi-year baseline is independent of the \textit{TESS} sampling. For each light curve we compute the Lomb--Scargle periodogram and measure the maximum power in windows centered at$f_0= 1/P$, $f_0/2$, $2f_0$, $|f_0\pm1|$, and $|f_0\pm2|$\, cycles per day. These cover the fundamental, its sub-harmonic and harmonic, and the daily aliases of ZTF's nightly sampling. Windows within $0.05$ cycles per day of an integer frequency are excluded. To judge whether the power in a window is unusually high, we draw 20,000 other windows of the same width at random positions in the same periodogram (excluding the tested windows and integer-frequency regions) and record the maximum power in each. The $p$-value of a window is the fraction of these random windows whose maximum power equals or exceeds the observed maximum. We multiply each $p$-value by the number of testable windows and light curves tested for that star (a Bonferroni correction) and call a signal detected if the corrected $p<0.01$.

Analysis via ZTF light curves identified 4 targets where the periodic signal can be attributed to a neighboring star: TIC 446421160 (illustrated in Figure \ref{fig:crowding1}), TIC 136513953, TIC 159157551 and TIC 470600099. The \textit{TESS} pixel check rejects 6 candidates (TIC 136513953, 159157551, 333730653, 378133824, 446421160, 470600099). Two stars have no usable ZTF light curve (TIC 140045538 and 378133824), so they are analyzed only with \textit{TESS}. The two checks overlap on four stars (TIC 136513953, 159157551, 446421160, 470600099), and the ZTF check adds no further rejections. TIC 330795013 gave an inconclusive ZTF and \textit{TESS} check, as it remains unresolved from its WD companion, which is $3"$ away. Thus, we reject seven stars due to contamination, leaving eighteen M dwarfs with measured periods. Figure~\ref{fig:tessztf} demonstrates TIC 160272538, for which TESS and ZTF photometry match for a 0.6758 day period. 

\begin{figure*}
\centering
\includegraphics[width=\textwidth]{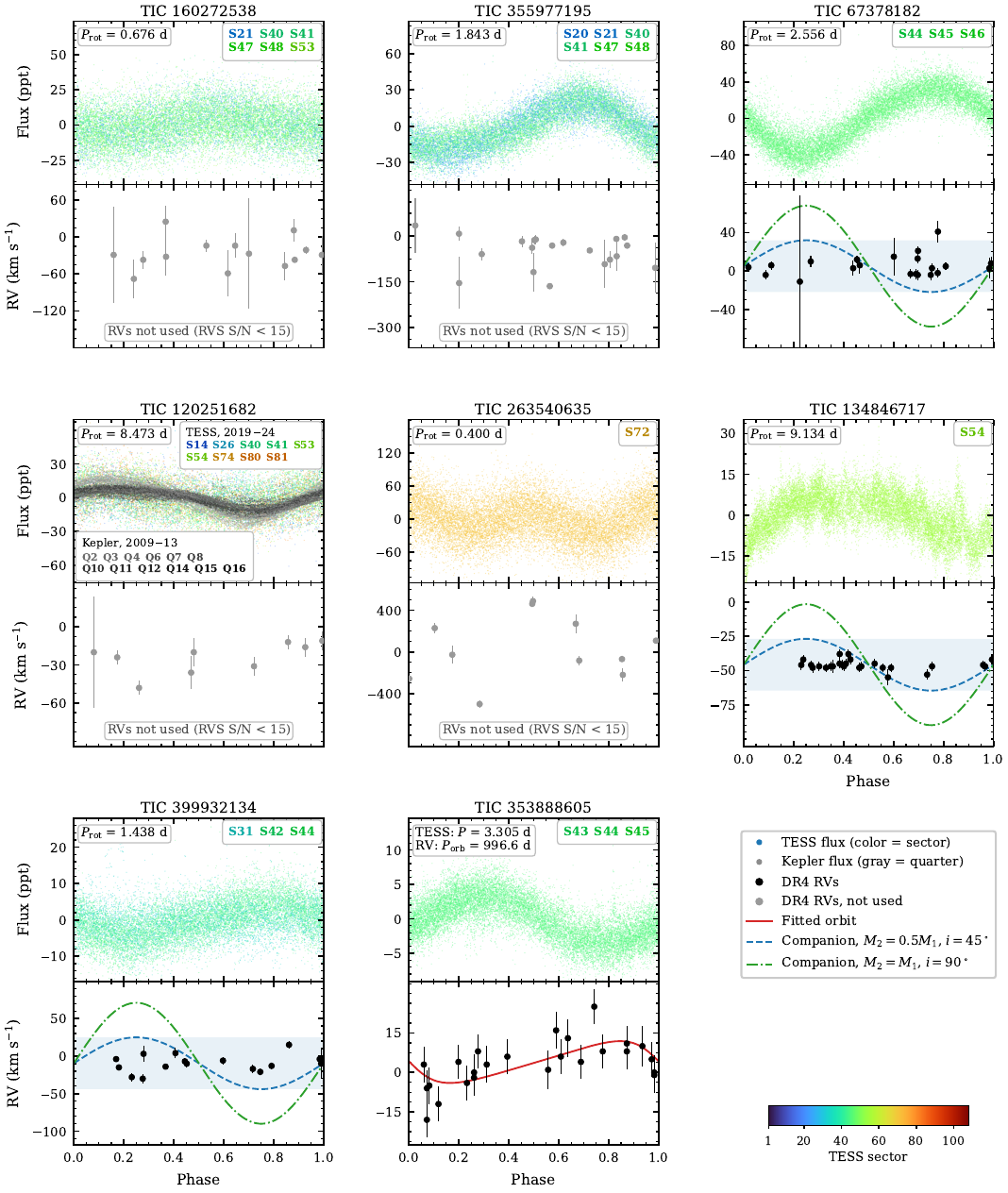}
\caption{\textit{TESS} photometry and Gaia DR4 radial velocities of the six rotators and the two intermediate-separation binaries. For each star the top panel shows the \textit{TESS} SPOC 120s PDCSAP flux, phase-folded on the rotation period. Points are colored by sector, using the same color scale as Fig.~\ref{fig:tess_rv_tight}. The bottom panel shows our radial velocities from the Gaia DR4 epoch RVS spectra, folded on the same period. Gray points are stars whose RVS spectra have $S/N < 15$; their velocities are not used. For the flat-RV stars, the dashed blue and dash-dotted green curves show the signal expected from a companion of $0.5\,M_1$ at $i = 45^\circ$ and of $M_1$ at $i = 90^\circ$ on the rotation period. The shaded band marks the amplitude of the first. For TIC~353888605, the velocities are folded on the 996.6-d astrometric orbit, shown in red with a fitted jitter term.}
\label{fig:tess_rv_wide}
\end{figure*}

\begin{figure*}
\centering
\includegraphics[width=\textwidth]{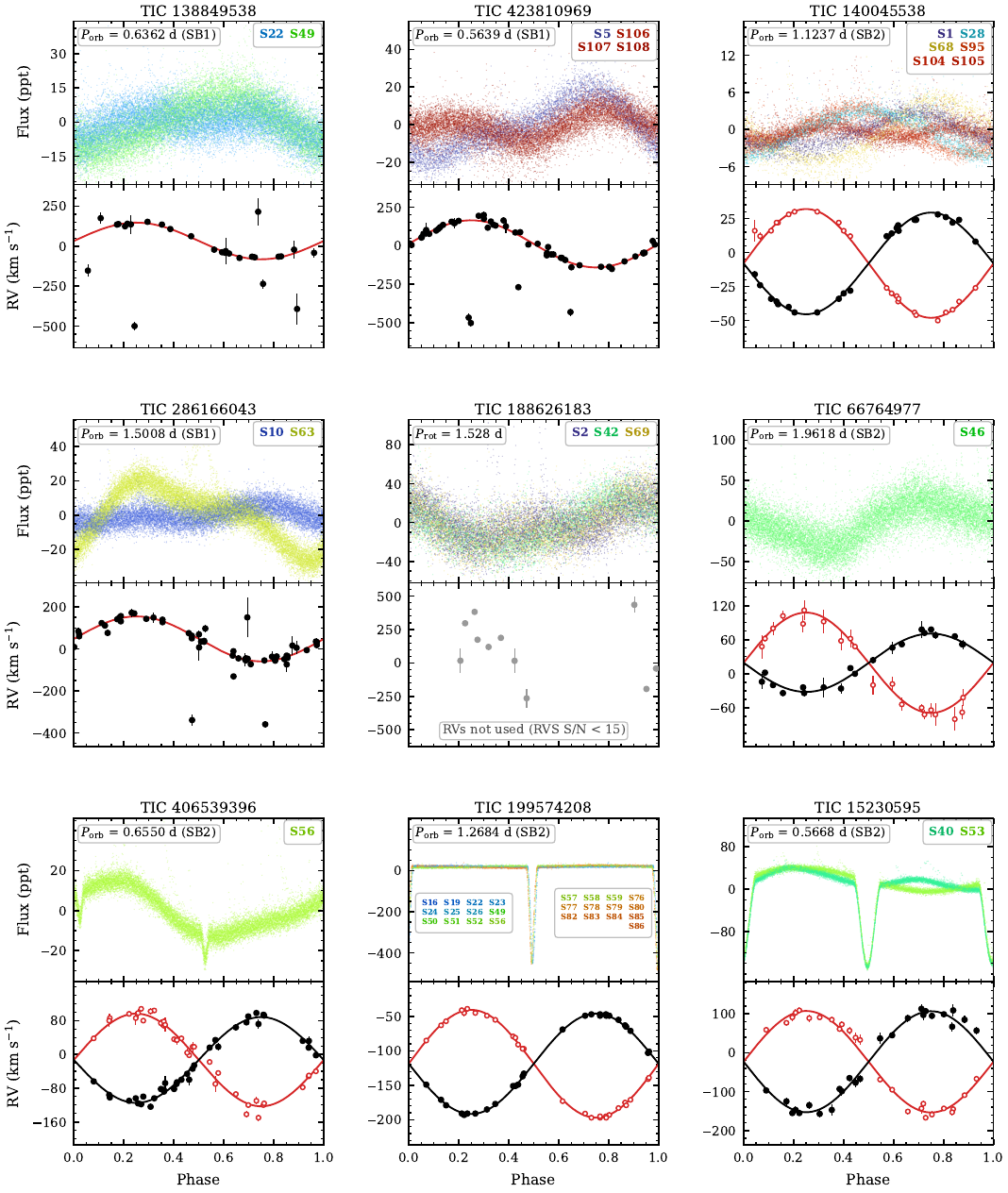}
\caption{As Fig.~\ref{fig:tess_rv_wide}, for the six tight non-eclipsing binaries (top two rows) and the three tight eclipsing binaries (bottom row). Each star is phase-folded on its spectroscopic orbital period. Sector colors follow the same scale as Fig.~\ref{fig:tess_rv_wide}. For single-lined (SB1) systems, the red curve is a circular orbit fitted with a robust (soft-$\ell_1$) loss, so the few outlying epochs carry little weight. For double-lined (SB2) systems, red open and black filled circles are the two components, each with its fitted orbit. TIC~188626183 shows no RV orbit, and its velocities are not used ($S/N < 15$).}
\label{fig:tess_rv_tight}
\end{figure*}

Of the eighteen M dwarfs with measured periods that are both significant and non-contaminated, we only consider our sample to contain seventeen stars. We exclude TIC 352772057 for other reasons, detailed in Sect.~\ref{sec:inclusive}. We show the photometric modulation of all seventeen targets in Figs.~\ref{fig:tess_rv_wide} and ~\ref{fig:tess_rv_tight}.

\subsection{Identifying Binaries}\label{sec:binaries}

\begin{figure*} 
    \centering
    \includegraphics[width=1\linewidth]{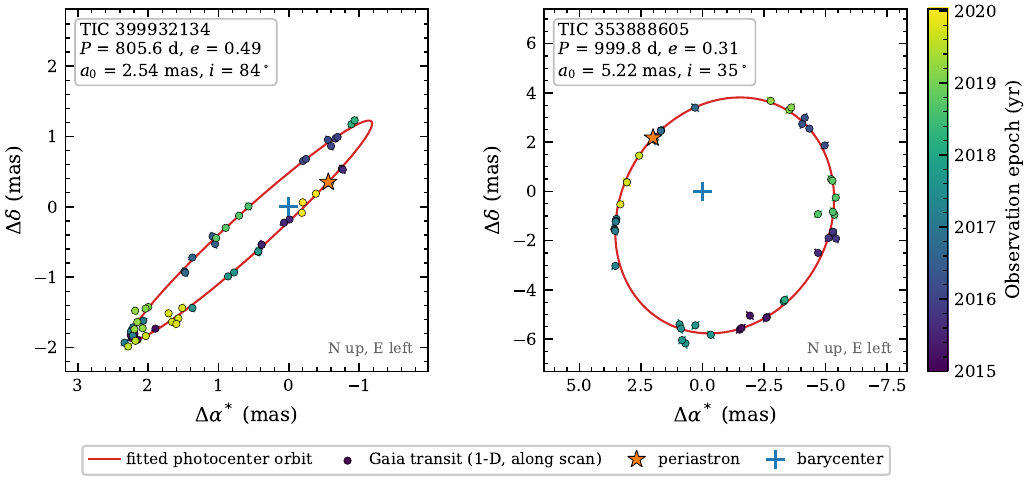}
    \caption{Our fits to the Gaia DR4 epoch astrometry for the two intermediate separation binaries, TIC 399932134 (left) and TIC 353888605 (right). Each panel shows the photocenter's sky motion relative to the system barycenter (blue plus) in $\Delta\alpha^{*}$ and $\Delta\delta$ (north up, east left). The red curve is the fitted photocenter orbit and the orange star marks periastron. Points are individual Gaia transits, colored by epoch. Fitted parameters differ slightly from the Gaia-reported values used in the tables.}
    \label{fig:astrometry}
\end{figure*}

All of our targets exist in wide binaries with an outer WD, where ``wide'' in this context means 100's to 1000's of AU. Our goal is to search for rapidly rotating M dwarfs in these wide binaries, as a test of gyrochronology. Our most pervasive false positive is that the M dwarf is itself a tight binary star, and hence the entire system is a triple star system. In this case, the rapid rotation of the M dwarf may not be a hallmark of its evolution and a test of gyrochronology, but rather a result of tidal locking with a very close stellar companion. We define these as ``tight'' binaries, where this refers to orbital periods less than 10 days. These tight binaries may be eclipsing or non-eclipsing, with us invoking checks for both types. Finally, through the recent addition of epoch astrometry in Gaia DR4, we can check if the M dwarf consists of two stars in an ``intermediate separation'' binary, where here this refers to the type of binaries to which Gaia astrometry is sensitive to, which corresponds to approximately several AU. 

We identify and classify the binarity of the M dwarf according to several metrics.

\subsubsection{Eclipses}\label{sec:eclipses}

The easiest sign that an M dwarf is a tight binary is if there are stellar eclipses. This is seen for three of our targets: TIC 406539396, TIC 199574208 (aka CM Draconis) and TIC 15230595. All of these light curves are visible in the bottom row of Figure \ref{fig:tess_rv_tight}. 

\subsubsection{Gaia DR4 astrometry}\label{sec:dr4astrometry}

With Gaia DR4's release on December 2nd 2026, we now have astrometric parameters at every observing epoch, rather than average values. Four of our targets have Gaia DR4 astrometric orbits with a two-body orbit significance greater than 5, which is a typical threshold \citep{Halbwachs2023}. Two are intermediate separation orbits: TIC 399932134 ($P = 805.5$\,d, $e = 0.48$), and TIC 353888605 ($P = 996.6$\,d, $e = 0.29$). Both orbits are shown in Fig.~\ref{fig:astrometry}. 

The other two astrometric orbits are for tight binaries: TIC 286166043 ($P = 1.5008$ d) and TIC 140045538 ($P = 1.1237$ d). These two tight binaries have astrometric periods that match both the photometric modulation period and the DR4 radial velocity period (Sect.~\ref{sec:RVs}). A fifth of our targets, TIC 160272538, has a listed astrometric solution but its significance is low (1.1, below our threshold of 5).

\subsubsection{Gaia Renormalized Unit Weight Error (RUWE)}\label{sec:RUWE}

The renormalized unit weight error (RUWE) measures how well the five-parameter single-star model fits a source's
astrometry \citep{Lindegren2021}. Before the release of Gaia DR4 in December 2026, RUWE was the standard indicator of binarity in Gaia, with values above $\sim$1.4 taken to indicate photocenter motion from an unresolved companion \citep{Lindegren2018RUWE,Belokurov2020}. Now that epoch astrometry and orbital solutions are available (Sect.~\ref{sec:dr4astrometry}), RUWE is less important, but we nevertheless check it for all of our targets. We adopt the DR4 RUWE for all targets except TIC 399932134 (one of our intermediate-separation binaries), which has no DR4 RUWE; for this star we use the DR3 value. Fifteen of our 17 targets have RUWE $\leq 1.28$. The two exceptions are TIC 353888605 (15.87) and TIC 399932134 (9.35), the two intermediate-separation binaries, whose orbital periods of $\sim$2--3\,yr are comparable to the Gaia baseline, where RUWE is most sensitive. All of our tight binaries (Sects.~\ref{sec:RVs} and \ref{sec:eclipses}) have low RUWE, because their photocenter orbits are too small to affect the single-star fit. Two of them, TIC 86166043 and TIC 140045538, nevertheless have
significant DR4 astrometric orbits (Sect.~\ref{sec:dr4astrometry}). We therefore treat RUWE as a supplementary indicator: a high value flags a companion, but a low value does not rule one out.

\subsubsection{Radial Velocities}\label{sec:RVs}

\begin{figure}
\centering
\includegraphics[width=0.49\textwidth]{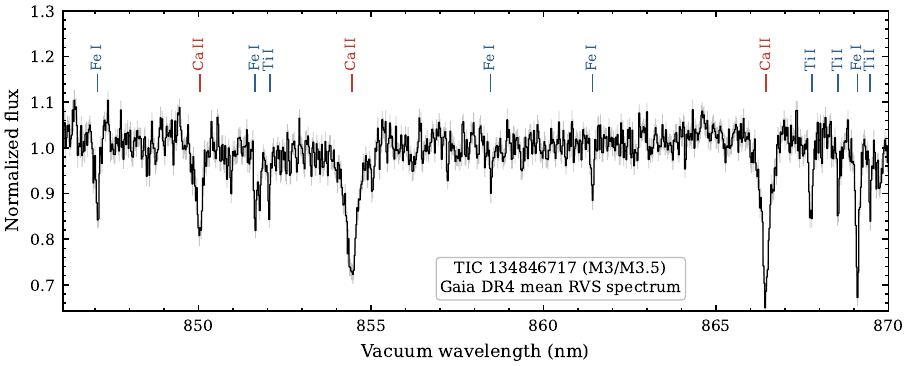}
\caption{The template used for all RV measurements: the Gaia DR4 mean RVS spectrum of TIC 134846717 (M3/M3.5).
The gray band shows the $1\sigma$ uncertainty. The CaII infrared triplet (red) and the strongest FeI and TiI lines (blue) are marked at their vacuum rest wavelengths.}
\label{fig:template}
\end{figure}

\begin{figure}
    \centering
    \includegraphics[width=1\linewidth]{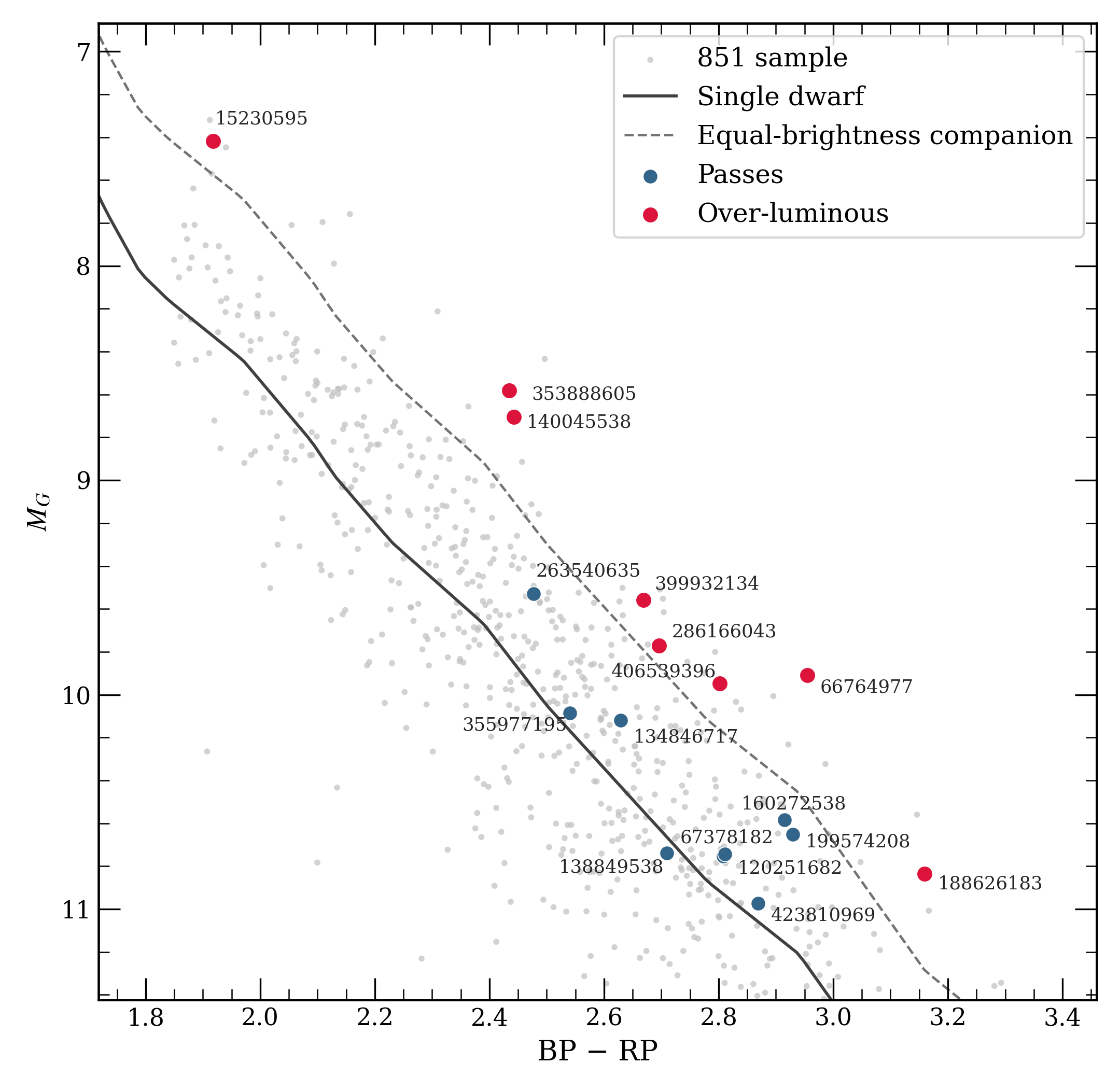}
    \caption{Gaia DR4 color–magnitude diagram of the 17 M dwarfs with candidate TESS rotation periods. The solid line is the single-dwarf sequence \citep{Pecaut2013}; the dashed line is offset 0.753 mag brighter, where an equal-brightness unresolved binary would lie. Red points are at least 0.753 mag overluminous and are flagged as unresolved binary candidates.}
    \label{fig:brightness}
\end{figure}

Gaia DR4 also provides epoch spectroscopy from the Radial Velocity Spectrometer (RVS), a medium-resolution
($R \approx 11,500$) spectrograph covering 845--872 nm around the Ca\,\textsc{ii} triplet \citep{Cropper2018}. Our targets have 18-62 observations per star over a $\sim$5.5\,yr baseline. All 17 of our targets have epoch spectra, but for the five faintest
($V \geq 16.0$) they are not informative: their Gaia DR4 mean RVS spectra have \texttt{rvs\_spec\_sig\_to\_noise}~$<15$, below which the Ca\,{\sc ii} triplet is not detected in individual epochs. We use the RVs to identify binary stars, which are revealed either through
Doppler reflex motion or through a second set of spectral lines (a double-lined spectroscopic binary, SB2). We
derive the RVs ourselves rather than use the published DR4 values, primarily because the DR4 pipeline treats two of our five SB2s
(TIC 406539396 and TIC 66764977) as single-lined (SB1), and it publishes no valid velocities for our fainter targets.
Our own measurements recover second lines in all five SB2s and yield more usable epochs per star.
Our RV measurements were derived as follows. We use TIC 134846717 (spectral
type M3/M3.5) as a template, since it is the brightest RV-constant M dwarf in
our sample and rotates slowly ($P_{\rm rot} = 9.1$\,d). It also has clearly
visible Ca\,{\sc ii} lines (Fig.~\ref{fig:template}). The template is the
average over all 27 observations of TIC 134846717. To measure the RVs of
TIC 134846717 itself, we instead use a leave-one-out template for each epoch:
the mean of the other 26 epochs, shifted to the rest frame.

Before measuring velocities, we rotationally broaden the template to match
each target. We fit a subset of the target's epochs with the template
convolved to $v\sin i = 3$, 10, 20, 30, 45 and 60\,km\,s$^{-1}$, and adopt
the value giving the lowest summed SB2 $\chi^2$. Selecting on the SB2 model
prevents an over-broadened template from absorbing the lines of a second star.
Because the template star rotates slowly ($v_{\rm eq} \approx 2$\,km\,s$^{-1}$)
and is observed at $R \approx 11{,}500$, no target has intrinsically narrower
lines. When applying the template to TIC 134846717 itself we apply no broadening.

For every epoch we then compute $\chi^2$ over a $\pm500$\,km\,s$^{-1}$ grid of
radial velocities, for both a single-lined (SB1) model and a double-lined (SB2) model in which the two stars have independent velocities $(v_1, v_2)$. In both, the continuum and line strengths are solved by linear least squares (\texttt{scipy.optimize.least\_squares}, \citealt{Virtanen2020}) at each trial velocity. Each SB1 velocity uncertainty is half the 16th--84th percentile width of the probability distribution $p(v) \propto \exp(-\Delta\chi^2/2)$, computed from the $\chi^2$ curve rescaled to a best-fit reduced $\chi^2$ of 1. We add 3\,km\,s$^{-1}$ in quadrature to account for imperfect template matching. We discard epochs with ambiguous velocities (a second $\chi^2$ minimum within $\Delta\chi^2 = 4$ lying more than 40\,km\,s$^{-1}$ away) or uncertainties above 100\,km\,s$^{-1}$, then clip at $5\sigma$ using the median absolute deviation.

We then search the RVs of each star blindly for periodicities between 0.15 and 3000\,d, computing false-alarm probabilities (FAPs) by shuffling the epochs, and adopt FAP $< 1\%$ as significant. On this basis we classify each target in one of four categories: uninformative (no useful RVs), flat (useful RVs but no significant periodic signal), SB1 (one set of spectral lines with significant periodic variability) and SB2 (two sets of spectral lines, both varying periodically).

For SB1s we fit a circular orbit using the scipy least squares optimization. We fit the systemic velocity $\gamma$, semi-amplitude $K$, period $P$ and phase $T_0$) to the velocities, starting from the period of the highest periodogram peak. For SB2s we fit a circular orbit ($\gamma$, $K_1$, $K_2$, $T_0$, $P$) in two steps. We first fit the orbit directly to the per-epoch $\chi^2(v_1, v_2)$ surfaces at candidate periods taken from periodograms of the SB1 velocities and of the line separation $|v_1 - v_2|$, capping each epoch's contribution so that no single epoch dominates. We then adopt, for each epoch, the $\chi^2$ minimum within 30\,km\,s$^{-1}$ of this orbit's prediction, discard epochs in which the two components are blended ($|v_1 - v_2| < 30$\,km\,s$^{-1}$), and refit the orbit to these velocities by least squares with $3\sigma$ clipping. Uncertainties on the SB2 orbital parameters come from 500 bootstrap resamplings of the epochs.

In Figs.~\ref{fig:tess_rv_wide} and ~\ref{fig:tess_rv_tight} we show the RVs for all targets. For ``flat'' cases we superimpose over the data two hypothetical RV curves: one produced by a companion at half the mass of the M dwarf, inclined by $45^{\circ}$, and one produced by a companion of the same mass, with an inclination of $90^{\circ}$, i.e. the maximum realistic RV signal. In all three cases (TIC 67378182, TIC 134846717 and TIC 399932134) we see that RVs would have been sensitive to some tight binary orbits, but the precision is such that we cannot definitively rule out a tight binary. We note that TIC 399932134 is characterized as RV-flat, despite having a clear astrometric orbit at 805.5 days. Our other intermediate separation binary TIC 353888605, on the other hand, has a weak RV signal at its astrometric period 996.6 days.

\begin{figure}
    \centering
    \includegraphics[width=1\linewidth]{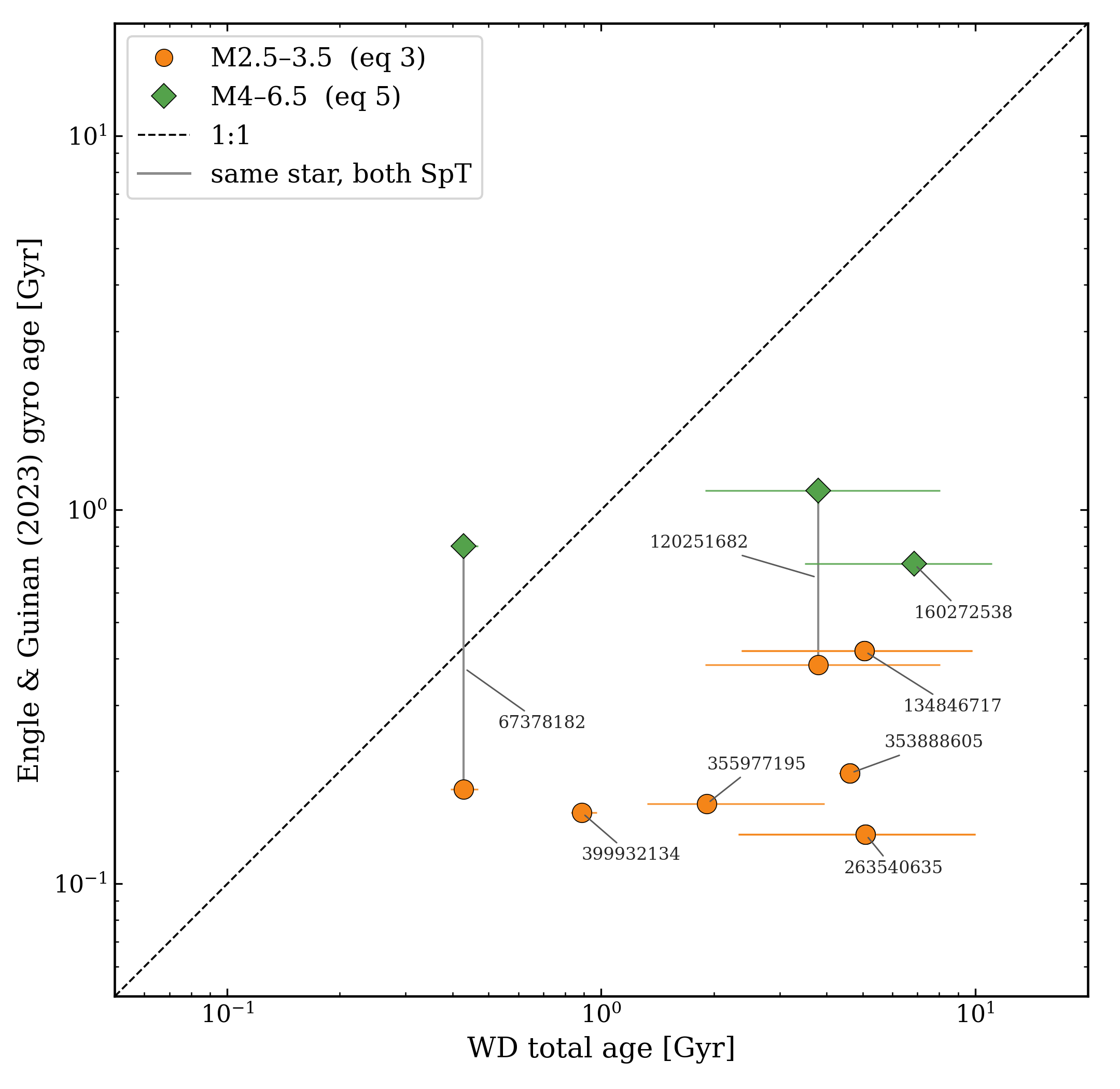}
    \caption{M dwarf ages derived from the \cite{Engle2023} gyrochrone model plotted against the total age of its white dwarf companion. The dashed line marks equal ages. Points are colored by the spectral-type bin used to choose the relation. Spectral types are determined based on Gaia $G_{\rm BP}-G_{\rm RP}$ and $G-G_{\rm RP}$ colors using \cite{Pecaut2013}. For two M dwarfs (TIC 67378182 and TIC 120251682), these subtypes disagree, and thus we plot the ages resulting from both spectral type bins.}
    \label{fig:engle_gyro}
\end{figure}

\subsubsection{Over-luminosity}\label{sec:overluminosity}

We compare each star’s absolute magnitude to the single-dwarf sequence of \citet{Pecaut2013} at the same BP$-$RP. An equal-brightness unresolved companion would make a star brighter by $2.5\log_{10}2 = 0.753$ mag; we therefore flag a star as overluminous if it lies at least 0.753 mag above the sequence in $M_G$ (Figure \ref{fig:brightness}). Nine of the seventeen M dwarfs pass this test with eight failures.

\subsection{Gyrochronology Models}
 We apply a gyrochrone model to the sample of eight M dwarfs with a rotation rate that we do not suspect to be a tight binary (this includes the two intermediate separation binaries). We use the age--rotation relations of \cite{Engle2023}, which express $\log_{10}(t/\mathrm{Gyr})$ as a linear function of rotation period in three spectral-type bins. Each star is assigned to a bin from its Gaia DR3 $G_{\rm BP}-G_{\rm RP}$ and $G-G_{\rm RP}$ colors, converted to spectral type on the \cite{Pecaut2013} main-sequence scale. Stars from M2.5 to M3.5 use Equation (3), and stars of type M4 and later use Equation (5). Two stars differ in spectral type across this equation-defining boundary based on the use of either $G_{\rm BP}-G_{\rm RP}$ color and $G-G_{\rm RP}$. For these systems, we calculate the age from both spectral type bins. 
 
Each relation is piecewise, with the cutoff based on the rotation period of the star. The slope flattens at a break near $P_{\rm rot} \approx 23$--$25$ days, which \cite{Engle2023} associates with the recoupling of the stellar interior. The periods in this sample run from $0.400$ to $9.13$ days, short of that break, so every star is evaluated on the steep young-track segment. The gyrochronological age is $t = 10^{aP_{\rm rot}+b}$. Vertical uncertainties are propagated from the published uncertainties on the coefficients $a$ and $b$. All results are summarized in Table \ref{tab:sample}.
 
 
\definecolor{failred}{HTML}{DC143C}
\definecolor{passblue}{HTML}{33658A}
\begin{table*}
\centering
\scriptsize
\setlength{\tabcolsep}{1.5pt}
\renewcommand{\arraystretch}{1.3}
\caption{Properties of the final sample, grouped by classification. Blue indicates a binarity check was passed (no evidence of a companion) and red indicates it was failed (evidence of a companion). A dash means the check could not be applied.}
\label{tab:sample}
\begin{tabular*}{\textwidth}{@{\extracolsep{\fill}} cc@{\hspace{4pt}}cccc@{\hspace{4pt}}ccc@{\hspace{4pt}}cccccc@{\hspace{4pt}}ccc @{}}
\toprule
\multicolumn{2}{c}{Identifiers} & \multicolumn{4}{c}{Stellar type} & \multicolumn{3}{c}{Rotation detection} & \multicolumn{6}{c}{Binary checks} & \multicolumn{3}{c}{Age} \\
\cmidrule(lr){1-2} \cmidrule(lr){3-6} \cmidrule(lr){7-9} \cmidrule(lr){10-15} \cmidrule(lr){16-18}
MD TIC & WD TIC & $V$ & BP$-$RP & $G-G_{\rm RP}$ & SpT & $P_{\rm rot}$ & ZTF & TESS & RUWE & $\Delta M_G$ & Ecl. & Astr. & RV & $P_{\rm orb}$ & WD cool. & WD tot. & MD \\
 &  & (mag) &  &  &  & (d) &  &  &  & (mag) &  &  &  & (d) & (Gyr) & (Gyr) & (Gyr) \\
\midrule
\multicolumn{18}{l}{\textit{Single Rotators}} \\
160272538 & 160272537 & 16.7 & 2.91 & 1.24 & M4 & 0.676 & On & On & \textcolor{passblue}{1.22} & \textcolor{passblue}{0.57} & \textcolor{passblue}{$\times$} & \textcolor{passblue}{$\times$} & -- & -- & 0.10 & 6.86 & 0.72 \\
355977195 & 355977196 & 16.0 & 2.54 & 1.15 & M3 & 1.843 & Incon. & On & \textcolor{passblue}{1.04} & \textcolor{passblue}{0.08} & \textcolor{passblue}{$\times$} & \textcolor{passblue}{$\times$} & -- & -- & 0.15 & 1.92 & 0.16 \\
67378182 & 801131732 & 15.4 & 2.80 & 1.22 & M3.5/M4 & 2.556 & On & On & \textcolor{passblue}{1.09} & \textcolor{passblue}{0.18} & \textcolor{passblue}{$\times$} & \textcolor{passblue}{$\times$} & \textcolor{passblue}{Flat} & -- & 0.24 & 0.43 & 0.18/0.80 \\
120251682 & 1716398518 & 16.3 & 2.82 & 1.26 & M3.5/M4 & 8.473 & On & Unres. & \textcolor{passblue}{1.09} & \textcolor{passblue}{0.19} & \textcolor{passblue}{$\times$} & \textcolor{passblue}{$\times$} & -- & -- & 0.10 & 3.81 & 0.38/1.13 \\
263540635 & 840114038 & 17.4 & 2.44 & 1.15 & M2.5/M3 & 0.400 & On & On & \textcolor{passblue}{0.98} & \textcolor{passblue}{0.44} & \textcolor{passblue}{$\times$} & \textcolor{passblue}{$\times$} & -- & -- & 0.23 & 5.09 & 0.14/0.14 \\
134846717 & 134846687 & 14.1 & 2.62 & 1.18 & M3/M3.5 & 9.134 & On & On & \textcolor{passblue}{1.16} & \textcolor{passblue}{0.31} & \textcolor{passblue}{$\times$} & \textcolor{passblue}{$\times$} & \textcolor{passblue}{Flat} & -- & 0.05 & 5.05 & 0.42/0.42 \\
\midrule
\multicolumn{18}{l}{\textit{Intermediate separation binaries}} \\
399932134 & 640134871 & 14.7 & 2.66 & 1.19 & M3.5 & 1.438 & On & Unres. & \textcolor{failred}{9.35} & \textcolor{failred}{0.99} & \textcolor{passblue}{$\times$} & \textcolor{failred}{$\checkmark$} & \textcolor{passblue}{Flat} & \textcolor{failred}{805.5} & 0.49 & 0.89 & 0.16 \\
353888605 & 719967315 & 12.9 & 2.44 & 1.13 & M2.5/M3 & 3.305 & Incon. & On & \textcolor{failred}{15.87} & \textcolor{failred}{1.15} & \textcolor{passblue}{$\times$} & \textcolor{failred}{$\checkmark$} & \textcolor{failred}{SB1} & \textcolor{failred}{996.6} & 4.03 & 4.63 & 0.20/0.20 \\
\midrule
\multicolumn{18}{l}{\textit{Tight non-eclipsing binaries}} \\
138849538 & 138849541 & 15.5 & 2.71 & 1.20 & M3.5 & 0.636 & On & On & \textcolor{passblue}{1.21} & \textcolor{passblue}{-0.08} & \textcolor{passblue}{$\times$} & \textcolor{passblue}{$\times$} & \textcolor{failred}{SB1} & \textcolor{failred}{0.6362} & 0.61 & 6.64 & -- \\
423810969 & 423810968 & 15.4 & 2.87 & 1.24 & M4 & 0.564 & On & On & \textcolor{passblue}{1.24} & \textcolor{passblue}{0.09} & \textcolor{passblue}{$\times$} & \textcolor{passblue}{$\times$} & \textcolor{failred}{SB1} & \textcolor{failred}{0.5639} & 1.66 & 8.22 & -- \\
140045538 & 140045537 & 10.5 & 2.43 & 1.13 & M2.5/M3 & 1.123 & None & On & \textcolor{passblue}{1.16} & \textcolor{failred}{1.24} & \textcolor{passblue}{$\times$} & \textcolor{failred}{$\checkmark$} & \textcolor{failred}{SB2} & \textcolor{failred}{1.1237} & 1.63 & 8.09 & -- \\
286166043 & 901430319 & 15.1 & 2.68 & 1.20 & M3.5 & 1.499 & On & On & \textcolor{passblue}{1.28} & \textcolor{failred}{0.85} & \textcolor{passblue}{$\times$} & \textcolor{failred}{$\checkmark$} & \textcolor{failred}{SB1} & \textcolor{failred}{1.5008} & 6.33 & 11.71 & -- \\
188626183 & 2052253507 & 17.0 & 3.15 & 1.30 & M4.5 & 1.528 & On & On & \textcolor{passblue}{1.05} & \textcolor{failred}{1.20} & \textcolor{passblue}{$\times$} & \textcolor{passblue}{$\times$} & -- & -- & 2.88 & 8.48 & -- \\
66764977 & 1002167907 & 15.2 & 2.95 & 1.25 & M4 & 1.961 & On & On & \textcolor{passblue}{1.16} & \textcolor{failred}{1.36} & \textcolor{passblue}{$\times$} & \textcolor{passblue}{$\times$} & \textcolor{failred}{SB2} & \textcolor{failred}{1.9618} & 5.57 & 8.07 & -- \\
\midrule
\multicolumn{18}{l}{\textit{Tight eclipsing binaries}} \\
406539396 & 406539395 & 14.3 & 2.79 & 1.22 & M3.5/M4 & 0.656 & On & On & \textcolor{passblue}{1.18} & \textcolor{failred}{0.97} & \textcolor{failred}{$\checkmark$} & \textcolor{passblue}{$\times$} & \textcolor{failred}{SB2} & \textcolor{failred}{0.6550} & 5.01 & 6.48 & -- \\
199574208 & 199574211 & 13.0 & 2.92 & 1.25 & M4 & 1.268 & Incon. & On & \textcolor{passblue}{1.03} & \textcolor{passblue}{0.54} & \textcolor{failred}{$\checkmark$} & \textcolor{passblue}{$\times$} & \textcolor{failred}{SB2} & \textcolor{failred}{1.2684} & 2.42 & 6.69 & -- \\
15230595 & 1683268616 & 12.3 & 1.92 & 0.96 & M0.5 & 0.567 & On & On & \textcolor{passblue}{1.02} & \textcolor{failred}{0.91} & \textcolor{failred}{$\checkmark$} & \textcolor{passblue}{$\times$} & \textcolor{failred}{SB2} & \textcolor{failred}{0.5668} & 2.04 & 6.13 & -- \\
\bottomrule
\end{tabular*}
\end{table*}

\begin{table*}
\centering
\scriptsize
\setlength{\tabcolsep}{4pt}
\renewcommand{\arraystretch}{1.3}
\caption{Inner and outer separations of every system in Table~\ref{tab:sample} not classified as a single rotator. The inner orbit is the M dwarf and its close companion; the outer separation is the projected distance between the M dwarf and the white dwarf.}
\label{tab:tertiaries}
\begin{tabular*}{\textwidth}{@{\extracolsep{\fill}} cc c ccc cc @{}}
\toprule
\multicolumn{2}{c}{Identifiers} & & \multicolumn{3}{c}{Inner orbit, $a_{\rm in}$} & \multicolumn{2}{c}{Outer (MD--WD)} \\
\cmidrule(lr){1-2} \cmidrule(lr){4-6} \cmidrule(lr){7-8}
MD TIC & WD TIC & $P_{\rm in}$ (d) & (AU) & ($R_\odot$) & (mas) & $\rho_{\rm out}$ ($''$) & $s_{\rm out}$ (AU) \\
\midrule
\multicolumn{8}{l}{\textit{Tight non-eclipsing binaries}} \\
138849538 & 138849541 & 0.6362 & $\geq$0.013 & $\geq$2.7 & $\geq$0.25 & 36.8 & 1866 \\
423810969 & 423810968 & 0.5639 & $\geq$0.012 & $\geq$2.6 & $\geq$0.30 & 48.8 & 1962 \\
140045538 & 140045537 & 1.1237 & 0.020 & $\approx$4.2 & $\approx$1.31 & 28.7 & 426 \\
286166043 & 901430319 & 1.5008 & 0.024 & 5.2 & 0.37 & 72.3 & 4698 \\
188626183 & 2052253507 & -- & -- & -- & -- & 90.2 & 7335 \\
66764977 & 1002167907 & 1.9618 & $\geq$0.025 & $\geq$5.4 & $\geq$0.44 & 22.4 & 1272 \\
\midrule
\multicolumn{8}{l}{\textit{Tight eclipsing binaries}} \\
406539396 & 406539395 & 0.6550 & 0.013 & 2.8 & 0.33 & 9.5 & 374 \\
199574208 & 199574211 & 1.2684 & 0.018 & 3.8 & 1.19 & 26.7 & 397 \\
15230595 & 1683268616 & 0.5668 & 0.014 & 2.9 & 0.19 & 38.3 & 2668 \\
\midrule
\multicolumn{8}{l}{\textit{Intermediate separation binaries}} \\
399932134 & 640134871 & 805.5 & 1.42 & 306 & 23.1 & 4.1 & 251 \\
353888605 & 719967315 & 996.6 & 1.77 & 381 & 39.5 & 24.1 & 1085 \\
\bottomrule
\end{tabular*}
\end{table*}

\section{Results}\label{sec:results}

\subsection{M Dwarf Periods}
Of the 630 M dwarf--WD binaries with a full white dwarf total age, 359 have usable \textit{TESS} SPOC 120 s cadence PDCSAP light curves. We recover a statistically significant periodic signal for 25 of these, requiring three tests described in \ref{sec:periodsearch}. Contamination vetting rejects seven of these (Section ~\ref{sec:vetting}), and we exclude one more, TIC 352772057, as inconclusive. This leaves 17 uncontaminated systems with periods of 0.400--9.134 d. Using the binarity checks of Section ~\ref{sec:binaries}, we divide these into six single rotators, two rotators in intermediate separation binaries, six non-eclipsing tight binaries, and three eclipsing tight binaries.

The modulations in these systems differ in character: some are nearly constant in amplitude and shape across sectors, while others evolve visibly (Figures \ref{fig:tess_rv_wide} and \ref{fig:tess_rv_tight}). We typically expect tight binaries to show constant modulation and single rotators to show evolving modulation, as starspots evolve over time. However, neither behavior alone indicates whether a system is a binary or a single star. Tight binaries can show spot modulation. It is clearly visible in TIC 15230595, where the phase of modulation changes between sectors while retaining the same period. The same is true of CM Draconis; its modulation is not quite visible at the scale of our figures, but it has been studied in detail by \citet{Martin2024}. Conversely, a constant signal does not rule out a single star, since spots may simply be long lived. The single M4 dwarf GJ 1243 is a well-studied example: over four years of Kepler photometry its dominant starspot held a nearly fixed longitude, scattering by only ${\sim}0.05$ in phase, while a weaker second spot drifted and decayed on timescales of 100--500 days \citep{Davenport2015, Davenport2020}. 

For TIC 353888605, we observed constant modulation across its three sectors, but the sectors are consecutive, so the baseline is still short. TIC 120251682 has a much longer baseline, since Kepler data (2009--2013) confirm the period found in TESS (2019--2024). Its modulation is the most persistent in our sample: both missions fold on a single ephemeris, and an ephemeris fitted to Kepler alone predicts the TESS phase to within 0.1. A stable signal could in principle indicate a tight binary, in which ellipsoidal variation, reflection, and Doppler beaming are all fixed to the orbit in phase and amplitude. However, the signal of TIC 120251682 is not fixed: its amplitude falls by a factor of ${\sim}3$ across the Kepler quarters, and in 2021 (Sectors 40 and 41) its flux minimum shifts by ${\sim}0.25$ in phase before returning by 2024. This is the behavior of a long-lived spot evolving on a preferred longitude, as on GJ 1243, rather than of an orbital signal. Nevertheless, spot behavior alone cannot settle binarity, so we rely on our other metrics of binary classification, given these nuances.

We provide the details and justification for each system's placement into one of the four above classifications. Each system is labeled by its M dwarf TIC. Unless otherwise noted, both \textit{TESS} pixel analysis and ZTF place the signal on the M dwarf. Spectral types (Table~\ref{tab:sample}) come from Gaia DR3 $G_{\rm BP}-G_{\rm RP}$ and $G-G_{\rm RP}$, and we discuss them only when the two colors disagree.

\subsubsection{Single Rotators}

``Standard checks'' below refers to the four binarity checks applicable to every target: RUWE, $\Delta M_G$, eclipses, and a search for a photocenter orbit in the Gaia DR4 epoch astrometry (none found for any rotator). Where the DR4 RVS spectrum has \texttt{rvs\_spec\_sig\_to\_noise} $<15$ (Sect.~\ref{sec:RVs}), no RV test is possible. 

\textit{\textbf{TIC 160272538.}} We measure a 0.676 d rotation period (Figure \ref{fig:tessztf}). The system passes the standard checks, but no RV test was possible, so a close companion cannot be fully excluded. The WD has a cooling age of 0.10~Gyr and a total age of 6.86~Gyr, while the M dwarf's gyrochronological age is 0.72~Gyr -- the largest discrepancy in our sample. Because the system passes every binary check that could be applied, we classify it as a rotator.

\textit{\textbf{TIC 355977195.}} We measure a 1.843 d rotation period, which the TESS pixel analysis attributes to the M dwarf. ZTF cannot confirm it, as the sparse light curve (71 epochs) shows no significant power at this period. The system passes the standard checks, and no RV test was possible. The WD has a total age of 1.92 Gyr, while the M dwarf's gyrochronological age is 0.16 Gyr. Because no contamination check or available binary check argues against it, we classify this star as a rotator.

\textit{\textbf{TIC 67378182.}} The two colors give subtypes M3.5 and M4, respectively. We measure a 2.556 d rotation period. The system passes the standard checks and has flat DR4 RVs: a circular orbit at the TESS period improves the BIC by $<6$ over a constant velocity, and the best free-period orbit has a false-alarm probability $>1\%$ (from shuffling the epochs). The WD total age is 0.43 Gyr. The gyrochronological age is 0.18 Gyr assuming M3.5 (younger than the WD) and 0.80 Gyr assuming M4 (older than the WD; Figure~\ref{fig:engle_gyro}). Because every contamination check and binary check was passed, we classify this star as a rotator.

\textit{\textbf{TIC 120251682.}} The two colors give subtypes M3.5 and M4, respectively. We measure an 8.473 d rotation period. The \textit{TESS} pixel check cannot separate the M dwarf from its WD, which lies 3$''$ away. However, this period appears in all 12 quarters of Kepler data (KIC 5342558), and Kepler difference images and centroid motion place it on the M dwarf. The Kepler photometry is overlaid on the TESS photometry in Fig.~\ref{fig:tess_rv_wide}. There is a fairly consistent period and phase across both instruments, despite the over 6-year difference between the end of Kepler's primary mission and the start of TESS. The system passes the standard checks, and no RV test was possible. The WD total age is 3.81 Gyr, while the gyrochronological age is 0.38 Gyr (M3.5) or 1.13 Gyr (M4); both undershoot the WD age. Because Kepler confirms the signal and no binarity check argues against it, we classify it as a rotator.

\textit{\textbf{TIC 263540635.}} We measure a 0.200 d period in \textit{TESS}, and ZTF detects twice this period (0.400 d) on the M dwarf, so 0.400 d is likely the rotation period and 0.200 d its double-humped half. No neighboring star varies at this period. The system passes the standard checks, and no RV test was possible. The WD total age is 5.09 Gyr, versus a gyrochronological age of 0.14 Gyr. At 0.4 days, this is our fastest rotator. Even though this target passed the binarity checks, at such a rapid rotation it is reasonable to still suspect that it is a tight or even contact binary. There is only one sector of TESS data for TIC 263540635 so we cannot check for consistency in the signal. Nonetheless, we classify this star as a rotator.

\textit{\textbf{TIC 134846717.}} We measure a 9.134 d rotation period. As for TIC 67378182, the system passes the standard checks and has flat DR4 RVs. The WD has a total age of 5.05 Gyr, while the M dwarf's gyrochronological age is 0.42 Gyr for either subtype. We classify this star as a rotator.

\subsubsection{Intermediate Separation Binaries} \label{sec:intermediate}

Two targets have a Gaia DR4-determined wide astrometric orbit (800--1000~d), and a rapid M-dwarf rotation of a couple of days. This separation is too wide for the binary to have tidally synchronized the M-dwarf into such rapid rotation, so we interpret the signal as rotation, though the exact origin of this signal is ambiguous.

\textit{\textbf{TIC 399932134.}} We measure a 1.438 d period, which ZTF places on the M dwarf; the TESS pixel check is inconclusive because the signal is not cleanly separated from the WD. The system passes two of five binarity checks (no eclipses and flat RVs) but fails RUWE (9.35), $\Delta M_G$ (0.99), and the astrometric check. Gaia reports an astrometric orbit for its companion ($P=826$ d in DR3; $P=805.5\pm1.7$ d, $e=0.48$ in DR4), with a semi-major axis of 1.42 AU ($306\,R_\odot$), far too wide for tidal spin-up of the 1.438 d period, so we treat the signal as rotation (Figure \ref{fig:astrometry}). The DR4 epoch RVs show no signal at 1.438~d ($K<8$~km~s$^{-1}$ at 95\% confidence). 

From estimated parameters of the companion, it accounts for most of the over-luminosity and contributes roughly 45\% of the $G$-band light, so the 1.438~d signal could come from either star. We calculate a WD total age of 0.89 Gyr, and an M dwarf gyrochronological age of 0.16 Gyr. We therefore classify this system as an intermediate-separation binary whose rotation period is likely unaffected by its companion.

\textit{\textbf{TIC 353888605.}} We measure a 3.305 d period, which the TESS pixel check places on the M dwarf. The ZTF light curve is inconclusive (the $r$ band is saturated, and the signal appears only in the 2023 $g$-band season), but no neighboring star within 120$''$ varies at this period. The system passes only the eclipse check and fails RUWE (15.87), $\Delta M_G$ (1.15), the astrometric check, and the RV check (SB1). The DR4 orbit of the M dwarf is astrometric, with $P=996.6\pm2.8$~d, $e=0.29$ and a semi-major axis of 1.77 AU ($381\,R_\odot$; Figure~\ref{fig:astrometry}). Fitting the DR4 epoch RVs with the shape of this orbit, with an RV jitter term fitted simultaneously, gives $K=8.0\pm1.9$~km~s$^{-1}$ (SB1). This companion is far too wide to synchronize a 3.305 d rotation, so it is unlikely the source of the TESS photometric modulation.

\begin{figure*}
\centering
\includegraphics[width=\textwidth]{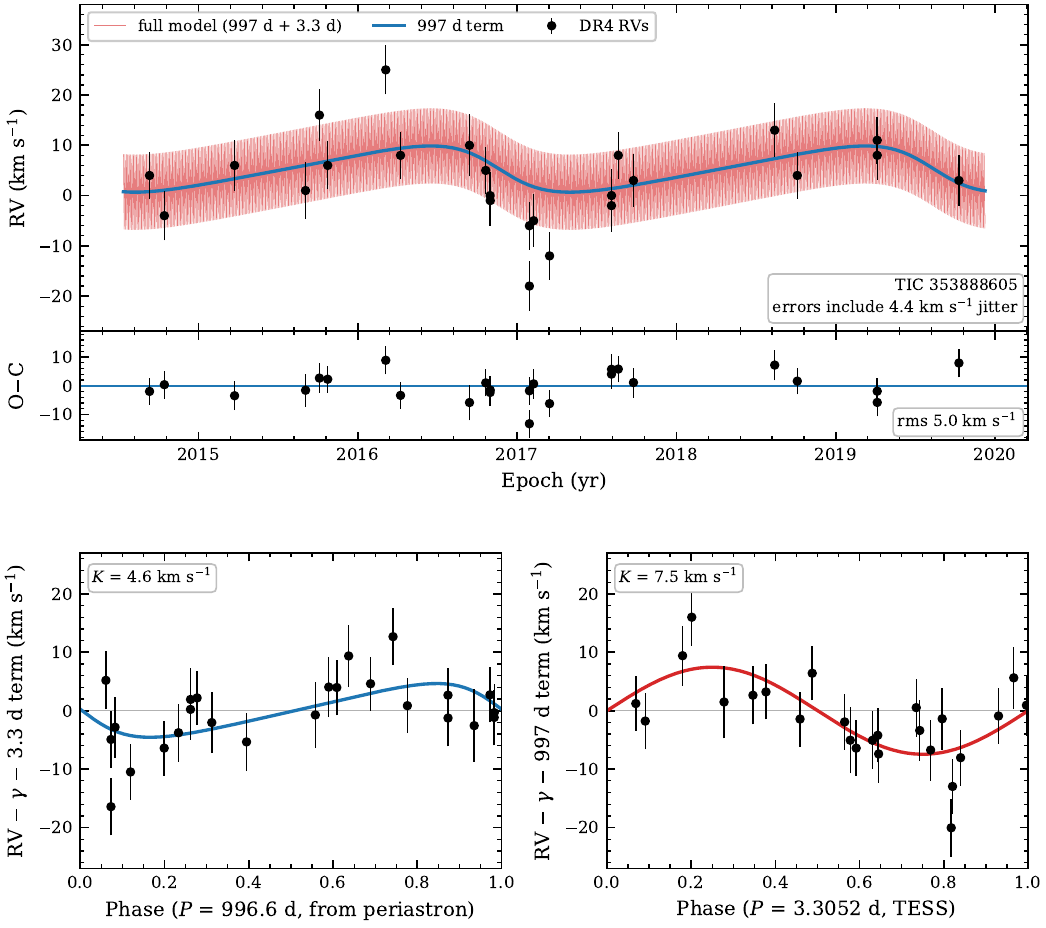}
\caption{Radial velocities of TIC 353888605 measured from \textit{Gaia} DR4 epoch RVS spectra, fitted with two Keplerians. The long-period orbit has its period and eccentricity fixed to the DR4 astrometric solution ($P = 996.6$\,d, $e = 0.29$). The 3.3\,d term is circular, with its period fixed to the \textit{TESS} rotation period. Error bars include a fitted jitter of 4.4\,km\,s$^{-1}$. \textit{Top:} RVs against time, showing the full model (red) and the 996.6\,d term alone (blue), with residuals below. \textit{Bottom:} each orbit phase-folded with the other subtracted. Adding the 996.6\,d orbit to a constant gives $\Delta$BIC $= 9.8$; then adding the 3.3\,d term gives $\Delta$BIC $= 8.5$.}
\label{fig:two_orbits_353888605}
\end{figure*}

We fit the DR4 RVs with a constant velocity, with the 996.6\,d orbit (period
and eccentricity fixed to the astrometric solution), and with the 996.6\,d orbit
plus a circular 3.3\,d orbit matching the TESS period
(Figure~\ref{fig:two_orbits_353888605}), and compare them using the Bayesian
Information Criterion (BIC). The 996.6\,d orbit is preferred over a constant by
$\Delta$BIC $= 9.8$. Adding the 3.3\,d orbit improves the fit by a further
$\Delta$BIC $= 8.5$, with $K = 7.5$\,km\,s$^{-1}$; in this joint fit the
996.6\,d semi-amplitude falls to 4.6\,km\,s$^{-1}$, consistent with the
4.8\,km\,s$^{-1}$ expected from the astrometric orbit. If both signals are real,
the system is a hierarchical quadruple: a 3.3\,d inner pair, the 996.6\,d
companion, and the WD at $\approx1000$\,AU. The photometry is consistent with
this: a single main-sequence companion matching the astrometric orbit accounts
for only $\approx0.6$ of the observed 1.15\,mag over-luminosity, whereas an
additional luminous star accounts for nearly all of it. That only one set of
lines is seen is expected, since the velocity separation in the 996.6\,d orbit
($\lesssim 10$\,km\,s$^{-1}$) is well below the RVS resolution. However, the RV
evidence for the 3.3\,d orbit is marginal, and higher-precision RVs are needed.
For now, we classify this system as an intermediate-separation binary, and
consider the source of the 3.3\,d signal undetermined.

\subsubsection{Tight Non-eclipsing Binaries}

For the following systems some or all of our tests for binarity indicate that the M dwarf is in fact a tight binary. Therefore, these are hierarchical triple star systems with an outer white dwarf companion. We thus do not calculate an M dwarf gyrochronological age, as we attribute each of the sub-10-day rotation periods to tidal locking. Otherwise put, the rapid rotation periods of these systems do not reflect their age. However, these triple star systems are interesting in their own right, so we provide some details here. We list the checks that were failed and note any that could not be applied.

\textit{\textbf{TIC 138849538.}} We measure a 0.636~d rotation period. The only check failed is RV: the DR4 radial velocities show an SB1 orbit with $P_{\rm orb}=0.6362$~d, matching the photometric period. Since the system is not over-luminous ($\Delta M_G=-0.08$), the inner companion is likely a second white dwarf. We calculate a WD total age of 6.64 Gyr for the outer white dwarf. 

\textit{\textbf{TIC 423810969.}} We measure a 0.564~d rotation period. The only check failed is RV: the DR4 radial velocities show an SB1 orbit with $P_{\rm orb}=0.5639$~d, matching the photometric period. The system is not over-luminous ($\Delta M_G=0.09$), so the inner companion is likely a faint second white dwarf. We calculate a WD total age of 8.22 Gyr for the outer white dwarf. 

\textit{\textbf{TIC 140045538.}} We measure a 1.123~d period. No ZTF light curve is available for this M dwarf because its position (RA $=329.4^{\circ}$, Dec $=-50.7^{\circ}$) falls outside the survey's sky coverage. So, we confirm that the signal originates on the M dwarf with the \textit{TESS} pixel check alone. The system passes RUWE (1.16) but fails $\Delta M_G$ (1.24), the astrometric check (a photocenter orbit), and RV (an SB2 orbit with $P_{\rm orb}=1.1237$ d, matching the photometric period). This M dwarf is also confirmed in the literature as a double-lined spectroscopic binary with an orbital period of 1.123~d \citep{JeffriesBromage1993, Baroch2018}. We calculate a WD total age of 8.09 Gyr for the outer white dwarf.

\textit{\textbf{TIC 286166043.}} We measure a 1.499~d period. The system passes RUWE (1.28) but fails $\Delta M_G$ (0.85), the astrometric check (a photocenter orbit), and RV (an SB1 orbit with $P_{\rm orb}=1.5008$ d, matching the photometric period). It is puzzling that the system is over-luminous yet appears as an SB1: an over-luminosity of this size would ordinarily indicate a companion bright enough to show a second set of lines. The photocenter orbit is as large as the M dwarf's own orbit, which instead suggests a companion that contributes little light, such as a white dwarf. We calculate a WD total age of 11.71~Gyr for the outer white dwarf, the oldest in our sample. 

\textit{\textbf{TIC 188626183.}} We measure a 1.528~d period. \citet{Drake2014Catalina} list this star as an eclipsing binary at twice this period, but its \textit{TESS} light curve shows no eclipses and a changing shape between sectors, so we interpret the signal as starspots. The system passes RUWE (1.05) and the astrometric check, but fails $\Delta M_G$ (1.20), and no RV test was possible. We therefore classify it as a likely unresolved binary, and do not use its period for gyrochronology. We calculate a WD total age of 8.48~Gyr for this system.

\textit{\textbf{TIC 66764977.}} We measure a 1.961~d period. The system passes RUWE (1.16), the eclipse check, and the astrometric check, but fails $\Delta M_G$ (1.36) and RV (an SB2 orbit with $P_{\rm orb}=1.9618$ d, matching the photometric period). We calculate a WD total age of 8.07~Gyr for this system. 

\subsubsection{Tight Eclipsing Binaries}

Three systems not only fail a binary check but also show clear eclipses in the TESS photometry. We emphasize, though, that these binaries are all detectable even if the eclipses are cut, i.e. they have strong out of eclipse modulations, like the rest of the sample.

\textit{\textbf{TIC 406539396.}} We measure a 0.656~d period. This is the orbital period of a known double-lined eclipsing binary of two M dwarfs ($P_{\rm orb}=0.655$ d; 0.33 and 0.32\,$M_\odot$) that forms a hierarchical triple with the WD \citep{PassCharbonneau2023}, and MEarth independently found the same period \citep{Newton2016}. The system passes the DR4 RUWE check (1.18) and the Gaia DR4 epoch astrometry yields no photocenter orbit, but it is eclipsing, fails the over-luminosity check with $\Delta M_G=0.97$, and shows an SB2 orbit with $P_{\rm orb}=0.6550$ d. We calculate a WD total age of 6.48~Gyr for this system, close to the 6.7~Gyr found by \citet{PassCharbonneau2023}. 

\textit{\textbf{TIC 199574208.}} This star is CM Draconis, a long-known benchmark eclipsing binary of two M dwarfs with a WD companion \citep{Lacy1977,Morales2009,Martin2024}. Our \textit{TESS} periodogram peaks at 0.634 d, half the orbital period, because each orbit contains two eclipses; we adopt the orbital period of 1.268 d. The TESS pixel check places the signal on the M dwarf, and no neighboring star within 120$''$ varies at this period; the ZTF light curve is inconclusive. The system passes RUWE (1.03), $\Delta M_G$ (0.54), and the astrometric check. However, it is eclipsing, and the DR4 radial velocities show an SB2 orbit with $P_{\rm orb}=1.2684$ d, matching the photometric period. We calculate a WD total age of 6.69 Gyr for this system. For comparison, published WD-based ages for CM Dra are $4.1\pm0.8$~Gyr \citep{Morales2009}, $8.5\pm3.5$~Gyr \citep{FeidenChaboyer2014} and $6.8\pm0.4$~Gyr \citep{RebassaMansergas2023}.

\textit{\textbf{TIC 15230595.}} The \textit{TESS} periodogram peaks at 0.283 d, half the orbital period: folded at 0.567 d, the light curve shows two detached eclipses per orbit, about 13\% deep, plus out-of-eclipse modulation. This eclipsing binary was first published by \citet{Kiraga2012} using ASAS photometry, and later classified as an eclipsing binary from Gaia DR3 \citep{Mowlavi2023}. The companion at $38''$ was identified as a white dwarf in Gaia DR2 \citep{JimenezEsteban2018, GentileFusillo2019} and listed as a co-moving pair by \citet{Schneider2019}, but to our knowledge the system has not previously been recognized or analyzed as a triple. We adopt 0.567 d as its period. The system passes RUWE (1.02) and the astrometric check. However, it is eclipsing, it fails the over-luminosity check with $\Delta M_G=0.91$, and the DR4 radial velocities show an SB2 orbit with $P_{\rm orb}=0.5668$~d, matching the photometric period. We calculate a WD total age of 6.13 Gyr for this system.

\subsubsection{Inconclusive Results}\label{sec:inclusive}

\textit{\textbf{TIC 352772057.}} We measure a 5.329~day period in a single \textit{TESS} sector, which the \textit{TESS} pixel check places on the M dwarf; the ZTF light curve is inconclusive. The system passes our M-dwarf and WD selections, the signal significance check and the contamination checks, so the signal is likely real, but it fails two binary checks (RUWE $=1.44$, $\Delta M_G=0.90$). The DR4 spectroscopy reveals measurable RVs with some variability but no discernible periodicity. TESS does not reveal any eclipses.

Because these metrics suggest binarity but we cannot recover an orbit, we cannot tell whether the 5.329~d signal is rotation or an orbital signature. We therefore exclude this target from our sample and encourage further follow-up to properly determine its nature.

\subsection{Gyrochronological Ages versus White Dwarf Ages}\label{sec:gyroresult}

Figure~\ref{fig:engle_gyro} compares the gyrochronological ages of the eight rotators (0.14--1.13 Gyr; Table~\ref{tab:sample}) with the total ages of their WD companions (0.43--6.86 Gyr). Seven systems fall below the one-to-one line, meaning their rotation ages are younger than their WD ages. The exception is TIC 67378182, whose position depends on the adopted spectral-type bin: its M3.5 age (0.18 Gyr) underestimates the WD age (0.43 Gyr) by 0.25 Gyr, while its M4 age (0.80 Gyr) overestimates it by 0.37 Gyr. None of the eight rotators has a gyrochronological age that agrees with its WD age within the uncertainties.

It is important to note what this result does and does not imply. The rotation periods we recover are all shorter than the break near $P_{\rm rot} \approx 23–25$ d in the gyrochrone, so every star is evaluated on the steep young-track segment, where the relations return ages of order 1 Gyr or younger. The comparison in Figure \ref{fig:engle_gyro} is therefore partly shaped by the limits of our sample: detecting periods beyond ~13 days is generally unreliable with TESS due to its 27-day sectors. Therefore, from this result, we draw a set of eight unique cases.

\subsection{Comparison with Cluster Rotation Sequences}
\begin{figure*}
    \centering
    \includegraphics[width=1\linewidth]{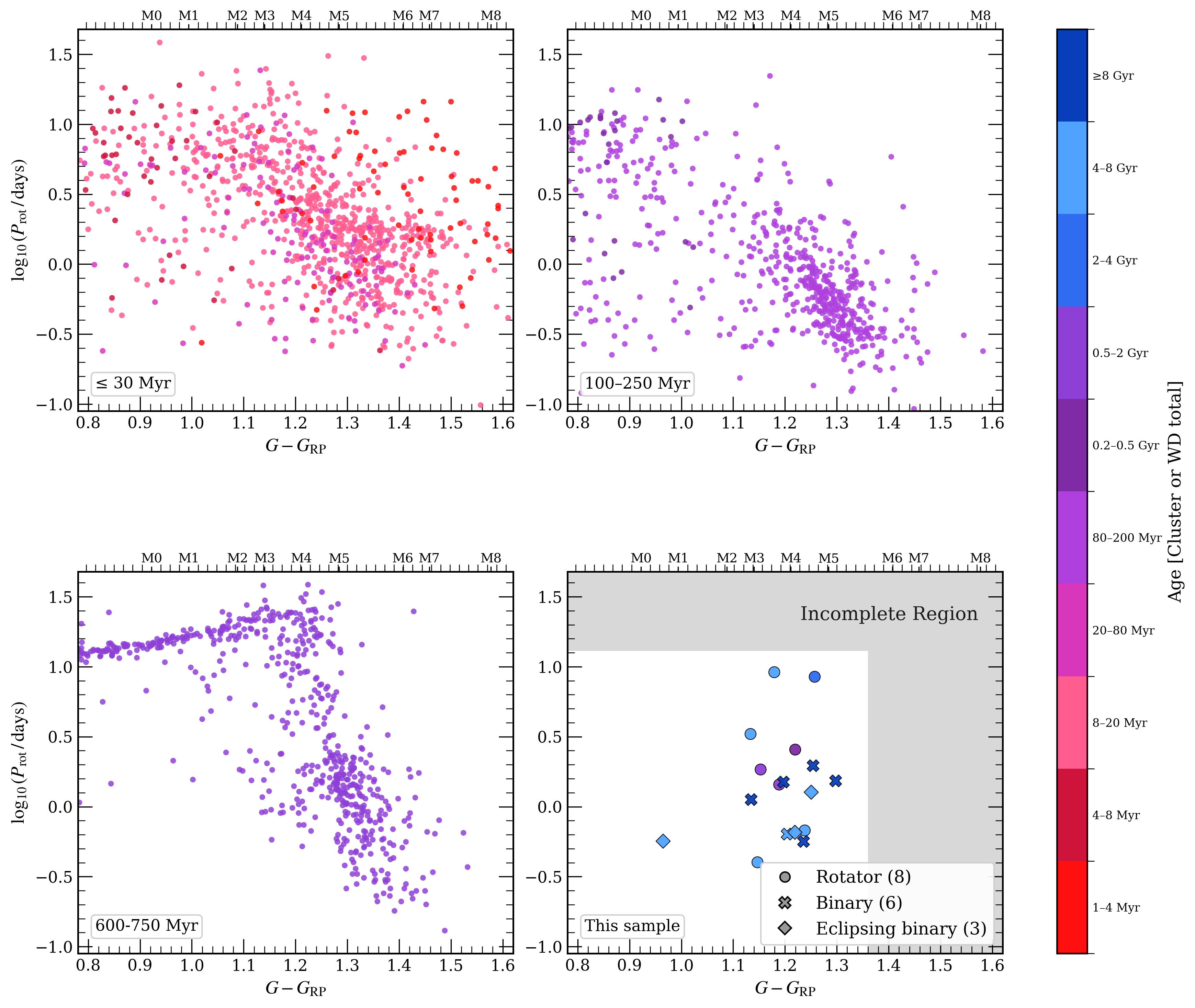}
    \caption{Rotation period versus Gaia DR3 $G-G_{\rm RP}$ for cluster samples from \cite{Popinchalk2021} and for this sample (bottom right). Cluster $G-G_{\rm RP}$ colors are the extinction-corrected values from that work, and the top axis marks the median color of spectral types M0-M8. Points in all four panels are colored by the same age bins, on a log scale. Each cluster is assigned its published age: $\rho$ Oph, NGC~2362, Upper Sco, and NGC 2547 ($\le 30$ Myr); the Pleiades, M50, and M34 (100--250 Myr); and Praesepe and the Hyades (600--750 Myr). Stars in this sample are colored by the total age of their white dwarf companion.}
    \label{fig:poppinchalkperiodcolor}
\end{figure*}

To place these stars in context, Figure \ref{fig:poppinchalkperiodcolor} compares our sample to the cluster rotation sequences of \cite{Popinchalk2021}. Three of the four panels reproduce their Figure 11; our stars, spanning $G-G_{\rm RP} \approx0.96-1.30$ and $P=0.400-9.134$ d, fill the fourth panel. All stars are colored by their assumed age; each cluster is assigned its published age while our sample is assigned its WD companion's total age. The shaded region marks where our \textit{TESS}-based search is incomplete: periods beyond ~13 d and colors redder than $G-G_{\rm RP} \approx 1.36$ (corresponding roughly to spectral type M6, see Figure \ref{fig:hr_spectype}). Slow rotators are therefore absent from our sample by construction, and the empty region should not be read as evidence that they do not exist. 

Within the colors we test, the eight rotators are scattered across the sequences of the 600-750 Myr clusters. None resemble the slow, converged sequence that old M dwarfs are expected to populate. This is the same conclusion as Section \ref{sec:gyroresult}, reached without any gyrochronological calibration. 

Two stars stand out as faster than most cluster stars of the same color: TIC 15230595 and TIC 263540635. The first is an eclipsing binary whose $0.567$ d period is the orbital period, so its position reflects tidal synchronization. The second, our fastest rotator at $P=0.400$d, lies in a sparsely populated part of all three cluster panels, which makes it difficult to place by cluster comparison alone. We discuss it further in Section \ref{sec:discussionrotators}.

\section{Discussion}\label{sec:discussion}

\subsection{Surprisingly old but fast rotating M dwarfs}\label{sec:discussionrotators}

We identify eight rapidly rotating M dwarfs ($P=0.400$--$9.134$ d) with wide WD companions: six single rotators and two with intermediate-separation companions too wide to synchronize the rotation (Sect.~\ref{sec:intermediate}). Each period is statistically significant and passes the contamination tests. The WD total ages are 0.43--6.86 Gyr, so these periods are much shorter than M dwarf spin-down models predict. Except for TIC 67378182, whose result depends on the adopted spectral-type bin (Section~\ref{sec:gyroresult}), the gyrochronological ages are all younger than the WD ages. We therefore consider all eight to be counterexamples to current models, with TIC 67378182 the least clear-cut.

We also identify two systems that rotate faster than stars of the same color in the \cite{Popinchalk2021} samples: TIC 15230595, an eclipsing binary, and TIC 263540635, the fastest rotator at $P=0.400$ days. We can attribute the unusually fast rotation period of the TIC 15230595 eclipsing binary to tidal synchronization. TIC 263540635, however, is harder to explain: it lies in a sparsely populated region of all three \citet{Popinchalk2021} panels and, with no usable DR4 RVs, could still be an unresolved tight binary. We therefore consider it our most peculiar rotator.

In Section \ref{sec:binaries}, we assess whether each M dwarf may be an unresolved tight binary whose rapid rotation is explained by tidal synchronization, using Gaia DR4 RUWE, the over-luminosity $\Delta M_G$, eclipses in the \textit{TESS} photometry, astrometric orbits fitted to the DR4 epoch astrometry, and DR4 radial velocities (RVs). All six of our rotators pass the RUWE, $\Delta M_G$, eclipse, and astrometric checks, and the two with usable RV time series (TIC 67378182 and TIC 134846717) show flat RVs. The RV test remains incomplete, however, because for the other four rotators (TIC 160272538, TIC 355977195, TIC 120251682, and TIC 263540635) the DR4 RVS spectra have \texttt{rvs\_spec\_sig\_to\_noise} $<15$, so no RV test was possible. These four are our least confident rotators, since an unresolved tight companion cannot be excluded for them.

We suspect that some of our claimed rotators, especially these four with useless RVs, may turn out to be non-eclipsing tight binaries. We have nine tight binaries, of which three eclipse. The eclipse probability of these three is approximately 10--20\%, and all three were detectable from out-of-eclipse modulation alone. For three eclipsing binaries, one would therefore expect $\sim$15--30 tight binaries in total, whereas we have found nine. These are small-number statistics, and the deficit could reflect incompleteness in our sample selection rather than hidden binaries among the rotators. Still, the possibility that some rotators are unresolved binaries remains open, and we encourage follow-up RV monitoring of the four rotators without clean RV data.

Even with complete RV coverage, our contamination and binarity checks are strong but not necessarily conclusive. Some signals we classify as rapid rotators could instead come from a tight binary or from undetected contamination by a variable neighbor. Residual \textit{TESS} systematics from imperfect detrending could also produce spurious periodic signals that mimic spot modulation. Although we took extensive precautions against such false signals, we cannot fully exclude them. Additionally, the \textit{TESS} observing cadence biases period detection. Each ~27 day sector consists of two ~13.7 day orbits separated by a gap for data downlink, so periods longer than ~13 days are generally unreliable. This limit applies only to \textit{TESS}: ZTF light curves span a much longer baseline and are not subject to the same cutoff. So, our period search is limited to periods shorter than ~13 days by construction. Only one of our targets serendipitously has Kepler photometry (TIC 120251682). Complementary rotation rate observations from the ground (e.g. Tierras, \citealt{GarciaMejia2020}) or space (e.g. PLATO, launching in 2027, \citealt{deAlmeida2020,Rauer2025}) would help.


\subsection{Triple star systems}

Our analysis uncovered nine M dwarfs that are likely tight binaries, forming triple star systems with an outer white dwarf. We catalog their basic orbital parameters in Table~\ref{tab:tertiaries}, whilst leaving a full characterization of their physical parameters to a future study.

Three of these tight binaries are eclipsing: 1) G~68-34 (TIC 406539396), which \citet{Pass2022} flagged as a likely binary and \citet{PassCharbonneau2023} confirmed as a double-lined eclipsing binary, 2) the well-studied CM Draconis (TIC 199574208; \citealt{Lacy1977,Morales2009,Martin2024}), and 3) TIC 15230595, which was identified as an eclipsing binary by \citet{Kiraga2012} but is the least studied of the three, with no spectroscopic orbit published prior to Gaia DR4 and no study recognizing it as a triple star system. All three eclipsing binaries we find are M + M double lined spectroscopic binaries (SB2s). A literature search reveals two other M+M eclipsing binaries with an outer white dwarf companion: LP 133-373 \citep{Vaccaro2007} and HIP 96515 \citep{Huelamo2009}. These two targets did not make our final sample of 17 due to earlier cuts.

In general, triple star systems containing a tight binary are not intrinsically rare. Nearly all close binaries have a tertiary companion (96\% for $P<3$ days, \citealt{Tokovinin2006}), and eclipsing binaries host wide ($10^3$--$10^4$ AU) companions 2.3 times more often than field stars \citep{Hwang2023}. Well-characterized examples in which the tertiary is a white dwarf and the inner binary contains two eclipsing M dwarfs are, however, rare. Our literature search uncovered five such systems, of which three are in our final sample.

Tides drive close binaries toward circular orbits and synchronized, aligned spins \citep{Zahn1977, Zahn1989}. Once a pair is synchronized, its rotation reflects the orbit rather than the age, so gyrochronology does not apply. This is also why rapid rotators in the field are dominated by tidally synchronized binaries rather than young single stars \citep{Simonian2019}. Observational constraints on tidal evolution come from the circularization periods of coeval binary populations in open clusters \citep{MathieuMazeh1988, Mathieu2004, MeibomMathieu2005, Milliman2014}, from spin synchronization in cluster binaries \citep{Meibom2006}, from Rossiter-McLaughlin measurements of spin-orbit alignment \citep{Wells2025,Spejcher2025,Spejcher2026}, from targeted studies of low-mass eclipsing binaries \citep{Triaud2017,Sethi2026}, and from large samples of field eclipsing and spectroscopic binaries \citep{VanEylen2016, PriceWhelanGoodman2018, JustesenAlbrecht2021, Bashi2023}. Nearly all of this work concerns FGK stars.

Similar to our goal of using white dwarfs to test the gyrochronology of fast-rotating single stars, white dwarfs may offer a new avenue for calibrating the strength and efficiency of tides in tight binaries. Radial velocities reveal the eccentricity. TESS photometry of spot modulations reveals the rotation rate. Rossiter-McLaughlin measurements reveal the spin-orbit obliquity. The WD reveals the age. 

Whilst a calibration of tides using WDs is beyond the scope of our work, our small sample of triple stars may represent a starting point in a new study of tides. Furthermore, this sample is expandable, e.g. through the \citet{Oddo2026a} M+M TESS eclipsing binary sample, around which there has been a search for circumbinary planets \citep{Oddo2026b}, but not white dwarfs. Improved astrometric parameters from Gaia DR4 will likely expand the \citet{ElBadry2021} wide binary catalogs, and hence expand the overall sample.

Finally we note that whilst we do not conduct a thorough investigation of the physical parameters of all of the triple star bodies, we make one additional note. For the five discovered tight SB2s, the two Keplerians have similar amplitudes, and hence the mass ratio must be close to 1. The three discovered tight SB1s all have larger Keplerian semi-amplitudes. For an object on such a short period to produce such a large Keplerian reflex motion on the M-dwarf yet not have a visible spectrum, it may be a dark-yet-massive companion, e.g. another white dwarf. Therefore, there is a suspicion that the three SB1s, TIC 138849538, TIC 423810969 and TIC 286166043, are triple star systems containing a tight M + WD inner binary and a wider WD. Such a configuration would have likely had a post common envelope phase. We leave a more thorough investigation to a future study.

\section{Summary \& Conclusion}\label{sec:conclusion}

We search 9,845 M dwarf--white dwarf wide binaries for M dwarf periodic variation. We first calculate the total age of the white dwarf in 630 systems. Among these systems, we measure rotation periods for 17 M dwarfs. We present two findings: (1) eight M dwarfs that rotate significantly faster than expected given their WD total ages, and (2) nine tight M dwarf binaries that, together with the white dwarf, form hierarchical triple systems. Of the nine tight binaries, three are eclipsing. Of the eight fast rotators, two are in intermediate separation binaries. WD total ages for the 17 systems range from 0.43 to 11.71 Gyr. 

The eight rapidly rotating M dwarfs have periods from 0.400 to 9.134 days, which also spans the full period range of the 17-system sample. Using the \cite{Engle2023} relation, we derive gyrochronological ages of 0.14 to 1.13 Gyr for these rotators. Nearly all of these ages undershoot the total system age given by the white dwarf, which ranges from 0.43 to 6.86 Gyr for this subsample. The discrepancy is often large: for the three systems with the largest offsets, the gyrochronological age is younger than the WD total age by 4.63-6.14 Gyr, with the largest being TIC 160272538 (0.72 Gyr versus 6.86 Gyr). Only one system, TIC 67378182, has a gyrochronological age that exceeds its WD total age, but this depends on which color-based spectral type is adopted (0.18 or 0.80 Gyr versus 0.43 Gyr). As a whole, these M dwarfs therefore appear much younger than their white dwarf companions, which, if the two stars are coeval, is inconsistent with current M dwarf spin-down models.

The other nine M dwarfs in our sample are likely tight binaries that form hierarchical triple star systems with an outer white dwarf. Their photometric periods, ranging from 0.564 to 1.961 days, most likely trace the inner orbits rather than single-star rotation, since tidal synchronization decouples rotation from age. Three of these systems are eclipsing: TIC 406539396, TIC 199574208 (CM Draconis), and TIC 15230595. These systems represent three of five known triples in the literature with an outer white dwarf and an inner binary of two eclipsing M dwarfs. Because the white dwarf supplies an independent total age, these systems are a starting point for calibrating tidal evolution in M dwarf binaries, a regime that previous work, which mostly concerns FGK stars, has left largely unconstrained.

Together, these results show that wide M dwarf--white dwarf binaries can test both gyrochronology and tidal theory. The eight rapid rotators are younger by their rotation than by their white dwarf companions, in contrast to standard M dwarf spin-down models. Our contamination and binarity checks argue against the most likely mundane explanations. These checks are not yet conclusive, and follow-up spectroscopy will likely confirm if they are hidden tight binaries, or single M dwarfs that truly are old yet rapidly rotating.

 \section{Acknowledgments}

This paper is the result of work stemming from the AST-192 Research For Credit class in Spring 2026 at Tufts University. With two exceptions, all analysis in this work was done ``by hand'', rather than with the use of AI/LLMs. The two exceptional cases were the handling of Gaia DR4 epoch astrometry and radial velocities, and the combined photometric analysis of the Kepler and TESS light curves for TIC 120251682, both of which were coded using Claude Opus 5.5. AI was used to help the generation of some of the figures. The paper was written by the human authors, with AI only used to provide some proof-reading and simple edits. The authors take full responsibility for the contents of this paper.

\bibliography{science_template} 

@misc{2018ascl.soft12013L,
  author        = {{Lightkurve Collaboration} and {Cardoso}, J. V. d. M. and {Hedges}, C. and {Gully-Santiago}, M. and {Saunders}, N. and {Cody}, A. M. and {Barclay}, T. and {Hall}, O. and {Sagear}, S. and {Turtelboom}, E. and {Zhang}, J. and {Tzanidakis}, A. and {Mighell}, K. and {Coughlin}, J. and {Bell}, K. and {Berta-Thompson}, Z. and {Williams}, P. and {Dotson}, J. and {Barentsen}, G.},
  title         = {{Lightkurve: Kepler and TESS time series analysis in Python}},
  howpublished  = {Astrophysics Source Code Library},
  year          = {2018},
  eprint        = {1812.013},
  archivePrefix = {ascl}
}

@article{2022ApJ...935..167A,
  author        = {{Astropy Collaboration} and {Price-Whelan}, Adrian M. and {Lim}, Pey Lian and {Earl}, Nicholas and {Starkman}, Nathaniel and {Bradley}, Larry and {Shupe}, David L. and {Patil}, Aarya A. and {Corrales}, Lia and {Brasseur}, C. E. and {N{\"o}the}, Maximilian and {Donath}, Axel and {Tollerud}, Erik and {Morris}, Brett M. and {Ginsburg}, Adam and {Vaher}, Eero and {Weaver}, Benjamin A. and {Tocknell}, James and {Jamieson}, William and {van Kerkwijk}, Marten H. and {Robitaille}, Thomas P. and {Merry}, Bruce and {Bachetti}, Matteo and {G{\"u}nther}, H. Moritz and {Aldcroft}, Thomas L. and {Alvarado-Montes}, Jaime A. and {Archibald}, Anne M. and {B{\'o}di}, Attila and {Bapat}, Shreyas and {Barentsen}, Geert and {Baz{\'a}n}, Juanjo and {Biswas}, Manish and {Boquien}, M{\'e}d{\'e}ric and {Burke}, D. J. and {Cara}, Daria and {Cara}, Mihai and {Conroy}, Kyle E. and {Conseil}, Simon and {Craig}, Matthew W. and {Cross}, Robert M. and {Cruz}, Kelle L. and {D'Eugenio}, Francesco and {Dencheva}, Nadia and {Devillepoix}, Hadrien A. R. and {Dietrich}, J{\"o}rg P. and {Eigenbrot}, Arthur Davis and {Erben}, Thomas and {Ferreira}, Leonardo and {Foreman-Mackey}, Daniel and {Fox}, Ryan and {Freij}, Nabil and {Garg}, Suyog and {Geda}, Robel and {Glattly}, Lauren and {Gondhalekar}, Yash and {Gordon}, Karl D. and {Grant}, David and {Greenfield}, Perry and {Groener}, Austen M. and {Guest}, Steve and {Gurovich}, Sebastian and {Handberg}, Rasmus and {Hart}, Akeem and {Hatfield-Dodds}, Zac and {Homeier}, Derek and {Hosseinzadeh}, Griffin and {Jenness}, Tim and {Jones}, Craig K. and {Joseph}, Prajwel and {Kalmbach}, J. Bryce and {Karamehmetoglu}, Emir and {Ka{\l}uszy{\'n}ski}, Miko{\l}aj and {Kelley}, Michael S. P. and {Kern}, Nicholas and {Kerzendorf}, Wolfgang E. and {Koch}, Eric W. and {Kulumani}, Shankar and {Lee}, Antony and {Ly}, Chun and {Ma}, Zhiyuan and {MacBride}, Conor and {Maljaars}, Jakob M. and {Muna}, Demitri and {Murphy}, N. A. and {Norman}, Henrik and {O'Steen}, Richard and {Oman}, Kyle A. and {Pacifici}, Camilla and {Pascual}, Sergio and {Pascual-Granado}, J. and {Patil}, Rohit R. and {Perren}, Gabriel I. and {Pickering}, Timothy E. and {Rastogi}, Tanuj and {Roulston}, Benjamin R. and {Ryan}, Daniel F. and {Rykoff}, Eli S. and {Sabater}, Jose and {Sakurikar}, Parikshit and {Salgado}, Jes{\'u}s and {Sanghi}, Aniket and {Saunders}, Nicholas and {Savchenko}, Volodymyr and {Schwardt}, Ludwig and {Seifert-Eckert}, Michael and {Shih}, Albert Y. and {Jain}, Anany Shrey and {Shukla}, Gyanendra and {Sick}, Jonathan and {Simpson}, Chris and {Singanamalla}, Sudheesh and {Singer}, Leo P. and {Singhal}, Jaladh and {Sinha}, Manodeep and {Sip{\H{o}}cz}, Brigitta M. and {Spitler}, Lee R. and {Stansby}, David and {Streicher}, Ole and {{\v{S}}umak}, Jani and {Swinbank}, John D. and {Taranu}, Dan S. and {Tewary}, Nikita and {Tremblay}, Grant R. and {de Val-Borro}, Miguel and {Van Kooten}, Samuel J. and {Vasovi{\'c}}, Zlatan and {Verma}, Shresth and {de Miranda Cardoso}, Jos{\'e} Vin{\'\i}cius and {Williams}, Peter K. G. and {Wilson}, Tom J. and {Winkel}, Benjamin and {Wood-Vasey}, W. M. and {Xue}, Rui and {Yoachim}, Peter and {Zhang}, Chen and {Zonca}, Andrea and {Astropy Project Contributors}},
  title         = {{The Astropy Project: Sustaining and Growing a Community-oriented Open-source Project and the Latest Major Release (v5.0) of the Core Package}},
  journal       = {\apj},
  year          = {2022},
  volume        = {935},
  number        = {2},
  pages         = {167},
  doi           = {10.3847/1538-4357/ac7c74},
  eprint        = {2206.14220},
  archivePrefix = {arXiv}
}

@article{Angus2015,
  author        = {{Angus}, Ruth and {Aigrain}, Suzanne and {Foreman-Mackey}, Daniel and {McQuillan}, Amy},
  title         = {{Calibrating gyrochronology using {Kepler} asteroseismic targets}},
  journal       = {\mnras},
  year          = {2015},
  volume        = {450},
  number        = {2},
  pages         = {1787--1798},
  doi           = {10.1093/mnras/stv423}
}

@article{Baluev2008,
  author        = {{Baluev}, R. V.},
  title         = {{Assessing the statistical significance of periodogram peaks}},
  journal       = {\mnras},
  year          = {2008},
  volume        = {385},
  number        = {3},
  pages         = {1279--1285},
  doi           = {10.1111/j.1365-2966.2008.12689.x},
  eprint        = {0711.0330},
  archivePrefix = {arXiv}
}

@article{Barnes2003,
  author        = {{Barnes}, Sydney A.},
  title         = {{On the Rotational Evolution of Solar- and Late-Type Stars, Its Magnetic Origins, and the Possibility of Stellar Gyrochronology}},
  journal       = {\apj},
  year          = {2003},
  volume        = {586},
  number        = {1},
  pages         = {464--479},
  doi           = {10.1086/367639}
}

@article{Barnes2007,
  author        = {{Barnes}, Sydney A.},
  title         = {{Ages for Illustrative Field Stars Using Gyrochronology: Viability, Limitations, and Errors}},
  journal       = {\apj},
  year          = {2007},
  volume        = {669},
  number        = {2},
  pages         = {1167--1189},
  doi           = {10.1086/519295}
}

@article{Baroch2018,
  author        = {{Baroch}, D. and {Morales}, J. C. and {Ribas}, I. and {Tal-Or}, L. and {Zechmeister}, M. and {Reiners}, A. and {Caballero}, J. A. and {Quirrenbach}, A. and {Amado}, P. J. and {Dreizler}, S. and {Lalitha}, S. and {Jeffers}, S. V. and {Lafarga}, M. and {B{\'e}jar}, V. J. S. and {Colom{\'e}}, J. and {Cort{\'e}s-Contreras}, M. and {D{\'\i}ez-Alonso}, E. and {Galad{\'\i}-Enr{\'\i}quez}, D. and {Guenther}, E. W. and {Hagen}, H.-J. and {Henning}, T. and {Herrero}, E. and {K{\'u}rster}, M. and {Montes}, D. and {Nagel}, E. and {Passegger}, V. M. and {Perger}, M. and {Rosich}, A. and {Schweitzer}, A. and {Seifert}, W.},
  title         = {{The CARMENES Search for Exoplanets around M Dwarfs: Nine New Double-line Spectroscopic Binary Stars}},
  journal       = {\aap},
  year          = {2018},
  volume        = {619},
  pages         = {A32},
  doi           = {10.1051/0004-6361/201833440},
  eprint        = {1808.06895},
  archivePrefix = {arXiv}
}

@article{Barrientos2021,
  author        = {{Barrientos}, Manuel and {Chanam{\'e}}, Julio},
  title         = {{Improved Constraints on the Initial-to-final Mass Relation of White Dwarfs Using Wide Binaries}},
  journal       = {\apj},
  year          = {2021},
  volume        = {923},
  pages         = {181},
  doi           = {10.3847/1538-4357/ac2f49},
  eprint        = {2102.07790},
  archivePrefix = {arXiv}
}

@article{Bashi2023,
  author        = {{Bashi}, Dolev and {Mazeh}, Tsevi and {Faigler}, Simchon},
  title         = {{Features of {Gaia} {DR3} spectroscopic binaries {I}. {Tidal} circularization of main-sequence stars}},
  journal       = {\mnras},
  year          = {2023},
  volume        = {522},
  number        = {1},
  pages         = {1184--1195},
  doi           = {10.1093/mnras/stad999}
}

@article{Bedard2020,
  author        = {{B{\'e}dard}, A. and {Bergeron}, P. and {Brassard}, P. and {Fontaine}, G.},
  title         = {{On the Spectral Evolution of Hot White Dwarf Stars. I. A Detailed Model Atmosphere Analysis of Hot White Dwarfs from SDSS DR12}},
  journal       = {\apj},
  year          = {2020},
  volume        = {901},
  number        = {2},
  pages         = {93},
  doi           = {10.3847/1538-4357/abafbe},
  eprint        = {2008.07469},
  archivePrefix = {arXiv}
}

@article{Bellm2019,
  author        = {{Bellm}, Eric C. and {Kulkarni}, Shrinivas R. and {Graham}, Matthew J. and {Dekany}, Richard and {Smith}, Roger M. and {Riddle}, Reed and {Masci}, Frank J. and {Helou}, George and {Prince}, Thomas A. and {Adams}, Scott M. and others},
  title         = {{The Zwicky Transient Facility: System Overview, Performance, and First Results}},
  journal       = {\pasp},
  year          = {2019},
  volume        = {131},
  number        = {995},
  pages         = {018002},
  doi           = {10.1088/1538-3873/aaecbe}
}

@article{Belokurov2020,
  author        = {{Belokurov}, Vasily and {Penoyre}, Zephyr and {Oh}, Semyeong and {Iorio}, Giuliano and {Hodgkin}, Simon and {Evans}, N. Wyn and {Everall}, Andrew and {Koposov}, Sergey E. and {Tout}, Christopher A. and {Izzard}, Robert and {Clarke}, Cathie J. and {Brown}, Anthony G. A.},
  title         = {{Unresolved stellar companions with {Gaia} {DR2} astrometry}},
  journal       = {\mnras},
  year          = {2020},
  volume        = {496},
  number        = {2},
  pages         = {1922--1940},
  doi           = {10.1093/mnras/staa1522}
}

@article{Brown2021,
  author        = {{Gaia Collaboration} and {Brown}, A. G. A. and {Vallenari}, A. and {Prusti}, T. and {de Bruijne}, J. H. J. and {Babusiaux}, C. and {Biermann}, M. and {Creevey}, O. L. and {Evans}, D. W. and {Eyer}, L. and {Hutton}, A. and others},
  title         = {{Gaia Early Data Release 3: Summary of the Contents and Survey Properties}},
  journal       = {\aap},
  year          = {2021},
  volume        = {649},
  pages         = {A1},
  doi           = {10.1051/0004-6361/202039657}
}

@article{Chiti2024,
  author        = {{Chiti}, Federica and {van Saders}, Jennifer L. and {Heintz}, Tyler M. and {Hermes}, J. J. and {Ong}, J. M. Joel and {Hey}, Daniel R. and {Ramirez-Weinhouse}, Michele M. and {Dugas}, Alison},
  title         = {{Rotation at the Fully Convective Boundary: Insights from Wide {WD} + {MS} Binary Systems}},
  journal       = {\apj},
  year          = {2024},
  volume        = {977},
  number        = {1},
  pages         = {15},
  doi           = {10.3847/1538-4357/ad856c}
}

@article{Choi2016,
  author        = {{Choi}, Jieun and {Dotter}, Aaron and {Conroy}, Charlie and {Cantiello}, Matteo and {Paxton}, Bill and {Johnson}, Benjamin D.},
  title         = {{Mesa Isochrones and Stellar Tracks (MIST). I. Solar-scaled Models}},
  journal       = {\apj},
  year          = {2016},
  volume        = {823},
  number        = {2},
  pages         = {102},
  doi           = {10.3847/0004-637X/823/2/102},
  eprint        = {1604.08592},
  archivePrefix = {arXiv}
}

@article{Claytor2022,
  author        = {{Claytor}, Zachary R. and {van Saders}, Jennifer L. and {Llama}, Joe and {Sadowski}, Peter and {Quach}, Brandon and {Avallone}, Ellis A.},
  title         = {{Recovery of {TESS} Stellar Rotation Periods Using Deep Learning}},
  journal       = {\apj},
  year          = {2022},
  volume        = {927},
  number        = {2},
  pages         = {219},
  doi           = {10.3847/1538-4357/ac498f}
}

@article{Cummings2018,
  author        = {{Cummings}, Jeffrey D. and {Kalirai}, Jason S. and {Tremblay}, P.-E. and {Ramirez-Ruiz}, Enrico and {Choi}, Jieun},
  title         = {{The White Dwarf Initial-Final Mass Relation for Progenitor Stars from 0.85 to 7.5 $M_{\odot}$}},
  journal       = {\apj},
  year          = {2018},
  volume        = {866},
  number        = {1},
  pages         = {21},
  doi           = {10.3847/1538-4357/aadfd6},
  eprint        = {1809.01673},
  archivePrefix = {arXiv}
}

@article{Curtis2020,
  author        = {{Curtis}, Jason Lee and {Ag{\"u}eros}, Marcel A. and {Matt}, Sean P. and {Covey}, Kevin R. and {Douglas}, Stephanie T. and {Angus}, Ruth and others},
  title         = {{When Do Stalled Stars Resume Spinning Down? Advancing Gyrochronology with {Ruprecht 147}}},
  journal       = {\apj},
  year          = {2020},
  volume        = {904},
  number        = {2},
  pages         = {140},
  doi           = {10.3847/1538-4357/abbf58}
}

@article{Davenport2020,
  author        = {{Davenport}, James R. A. and {Tovar Mendoza}, Guadalupe and {Hawley}, Suzanne L.},
  title         = {{10 Years of Stellar Activity for GJ 1243}},
  journal       = {\aj},
  year          = {2020},
  volume        = {160},
  number        = {1},
  pages         = {36},
  doi           = {10.3847/1538-3881/ab9536}
}

@article{Dotter2016,
  author        = {{Dotter}, Aaron},
  title         = {{MESA Isochrones and Stellar Tracks (MIST) 0: Methods for the Construction of Stellar Isochrones}},
  journal       = {\apjs},
  year          = {2016},
  volume        = {222},
  number        = {1},
  pages         = {8},
  doi           = {10.3847/0067-0049/222/1/8},
  eprint        = {1601.05144},
  archivePrefix = {arXiv}
}

@article{Drake2014Catalina,
  author        = {{Drake}, A. J. and {Graham}, M. J. and {Djorgovski}, S. G. and {Catelan}, M. and {Mahabal}, A. A. and {Torrealba}, G. and {Garc{\'\i}a-{\'A}lvarez}, D. and {Donalek}, C. and {Prieto}, J. L. and {Williams}, R. and {Larson}, S. and {Christensen}, E. and {Belokurov}, V. and {Koposov}, S. E. and {Beshore}, E. and {Boattini}, A. and {Gibbs}, A. and {Hill}, R. and {Kowalski}, R. and {Johnson}, J. and {Shelly}, F.},
  title         = {{The Catalina Surveys Periodic Variable Star Catalog}},
  journal       = {\apjs},
  year          = {2014},
  volume        = {213},
  number        = {1},
  pages         = {9},
  doi           = {10.1088/0067-0049/213/1/9}
}

@inproceedings{Dufour2017,
  author        = {{Dufour}, P. and {Blouin}, S. and {Coutu}, S. and {Fortin-Archambault}, M. and {Thibeault}, C. and {Bergeron}, P. and {Fontaine}, G.},
  title         = {{The Montreal White Dwarf Database: A Tool for the Community}},
  booktitle     = {20th European White Dwarf Workshop},
  editor        = {{Tremblay}, P.-E. and {G{\"a}nsicke}, B. and {Marsh}, T.},
  series        = {Astronomical Society of the Pacific Conference Series},
  year          = {2017},
  volume        = {509},
  pages         = {3},
  doi           = {10.48550/arXiv.1610.00986},
  eprint        = {1610.00986},
  archivePrefix = {arXiv}
}

@article{ElBadry2018,
  author        = {{El-Badry}, Kareem and {Rix}, Hans-Walter},
  title         = {{Imprints of white dwarf recoil in the separation distribution of Gaia wide binaries}},
  journal       = {\mnras},
  year          = {2018},
  volume        = {480},
  number        = {4},
  pages         = {4884--4902},
  doi           = {10.1093/mnras/sty2186},
  eprint        = {1807.06011},
  archivePrefix = {arXiv}
}

@article{ElBadry2021,
  author        = {{El-Badry}, Kareem and {Rix}, Hans-Walter and {Heintz}, Tyler M.},
  title         = {{A million binaries from {Gaia} {eDR3}: sample selection and validation of {Gaia} parallax uncertainties}},
  journal       = {\mnras},
  year          = {2021},
  volume        = {506},
  number        = {2},
  pages         = {2269--2295},
  doi           = {10.1093/mnras/stab323}
}

@article{Engle2023,
  author        = {{Engle}, Scott G. and {Guinan}, Edward F.},
  title         = {{Living with a {Red} {Dwarf}: The Rotation--Age Relationships of {M} {Dwarfs}}},
  journal       = {\apjl},
  year          = {2023},
  volume        = {954},
  number        = {2},
  pages         = {L50},
  doi           = {10.3847/2041-8213/acf472}
}

@article{FeidenChaboyer2014,
  author        = {{Feiden}, Gregory A. and {Chaboyer}, Brian},
  title         = {{Revised age for {CM} {Draconis} and {WD} 1633+572: Toward a resolution of model-observation radius discrepancies}},
  journal       = {\aap},
  year          = {2014},
  volume        = {571},
  pages         = {A70},
  doi           = {10.1051/0004-6361/201424288},
  eprint        = {1405.7051},
  archivePrefix = {arXiv}
}

@article{Fetherolf2023,
  author        = {{Fetherolf}, Tara and {Pepper}, Joshua and {Simpson}, Emilie and {Kane}, Stephen R. and {Mo{\v{c}}nik}, Teo and {English}, John Edward and others},
  title         = {{Variability Catalog of Stars Observed during the {TESS} Prime Mission}},
  journal       = {\apjs},
  year          = {2023},
  volume        = {268},
  number        = {1},
  pages         = {4},
  doi           = {10.3847/1538-4365/acdee5}
}

@article{Fontaine2001,
  author        = {{Fontaine}, G. and {Brassard}, P. and {Bergeron}, P.},
  title         = {{The Potential of White Dwarf Cosmochronology}},
  journal       = {\pasp},
  year          = {2001},
  volume        = {113},
  number        = {782},
  pages         = {409--435},
  doi           = {10.1086/319535}
}

@article{Garces2011,
  author        = {{Garc{\'e}s}, A. and {Catal{\'a}n}, S. and {Ribas}, I.},
  title         = {{Time evolution of high-energy emissions of low-mass stars. I. Age determination using stellar chronology with white dwarfs in wide binaries}},
  journal       = {\aap},
  year          = {2011},
  volume        = {531},
  pages         = {A7},
  doi           = {10.1051/0004-6361/201116775},
  eprint        = {1105.0287},
  archivePrefix = {arXiv}
}

@article{GentileFusillo2019,
  author        = {{Gentile Fusillo}, Nicola Pietro and {Tremblay}, Pier-Emmanuel and {G{\"a}nsicke}, Boris T. and {Manser}, Christopher J. and {Cunningham}, Tim and others},
  title         = {{A {Gaia} Data Release 2 catalogue of white dwarfs and a comparison with {SDSS}}},
  journal       = {\mnras},
  year          = {2019},
  volume        = {482},
  number        = {4},
  pages         = {4570--4591},
  doi           = {10.1093/mnras/sty3016}
}

@article{Gilbert2022,
  author        = {{Gilbert}, Emily A. and {Barclay}, Thomas and {Quintana}, Elisa V. and {Walkowicz}, Lucianne M. and {Vega}, Laura D. and {Schlieder}, Joshua E. and {Monsue}, Teresa and {Cale}, Bryson L. and {Collins}, Kevin I. and {Gaidos}, Eric and {El Mufti}, Mohammed and {Reefe}, Michael A. and {Plavchan}, Peter and {Tanner}, Angelle and {Wittenmyer}, Robert A. and {Wittrock}, Justin M. and {Jenkins}, Jon M. and {Latham}, David W. and {Ricker}, George R. and {Rose}, Mark E. and {Seager}, S. and {Vanderspek}, Roland K. and {Winn}, Joshua N.},
  title         = {{Flares, Rotation, and Planets of the AU Mic System from TESS Observations}},
  journal       = {\aj},
  year          = {2022},
  volume        = {163},
  number        = {4},
  pages         = {147},
  doi           = {10.3847/1538-3881/ac23ca},
  eprint        = {2109.03924},
  archivePrefix = {arXiv}
}

@article{GodoyRivera2021,
  author        = {{Godoy-Rivera}, Diego and {Pinsonneault}, Marc H. and {Rebull}, Luisa M.},
  title         = {{Stellar Rotation in the {Gaia} Era: Revised Open Clusters' Sequences}},
  journal       = {\apjs},
  year          = {2021},
  volume        = {257},
  number        = {2},
  pages         = {46},
  doi           = {10.3847/1538-4365/ac2058}
}

@article{Halbwachs2023,
  author        = {{Halbwachs}, Jean-Louis and {Pourbaix}, Dimitri and {Arenou}, Fr{\'e}d{\'e}ric and {Galluccio}, Laurent and {Guillout}, Patrick and {Bauchet}, Nathalie and {Marchal}, Olivier and {Sadowski}, Gilles and {Teyssier}, David},
  title         = {{Gaia Data Release 3. Astrometric binary star processing}},
  journal       = {\aap},
  year          = {2023},
  volume        = {674},
  pages         = {A9},
  doi           = {10.1051/0004-6361/202243969}
}

@article{Hawkins2020,
  author        = {{Hawkins}, Keith and {Lucey}, Madeline and {Ting}, Yuan-Sen and {Ji}, Alexander and {Katzberg}, Dustin and {Thompson}, Megan and {El-Badry}, Kareem and {Teske}, Johanna and {Nelson}, Tyler and {Carrillo}, Andreia},
  title         = {{Identical or fraternal twins? The chemical homogeneity of wide binaries from Gaia DR2}},
  journal       = {\mnras},
  year          = {2020},
  volume        = {492},
  number        = {1},
  pages         = {1164--1179},
  doi           = {10.1093/mnras/stz3132}
}

@article{Hedges2020,
  author        = {{Hedges}, Christina and {Angus}, Ruth and {Barentsen}, Geert and {Saunders}, Nicholas and {Montet}, Benjamin T. and {Gully-Santiago}, Michael},
  title         = {{Systematics-insensitive Periodogram for Finding Periods in {TESS} Observations of Long-period Rotators}},
  journal       = {RNAAS},
  year          = {2020},
  volume        = {4},
  number        = {12},
  pages         = {220},
  doi           = {10.3847/2515-5172/abd106}
}

@article{Huelamo2009,
  author        = {{Hu{\'e}lamo}, N. and {Vaz}, L. P. R. and {Torres}, C. A. O. and {Bergeron}, P. and {Melo}, C. H. F. and {Quast}, G. R.},
  title         = {{The triple system {HIP} 96515: a low-mass eclipsing binary with a {DB} white dwarf companion}},
  journal       = {\aap},
  year          = {2009},
  volume        = {503},
  number        = {3},
  pages         = {873--881},
  doi           = {10.1051/0004-6361/200811514}
}

@article{Hwang2023,
  author        = {{Hwang}, Hsiang-Chih},
  title         = {{The mystery in {Gaia} {DR3} triples: occurrence rates, orientations, and eccentricities of wide tertiaries around close binaries}},
  journal       = {\mnras},
  year          = {2023},
  volume        = {518},
  number        = {2},
  pages         = {1750--1760},
  doi           = {10.1093/mnras/stac3116},
  eprint        = {2208.02257},
  archivePrefix = {arXiv}
}

@article{JeffriesBromage1993,
  author        = {{Jeffries}, R. D. and {Bromage}, G. E.},
  title         = {{Gliese 841A: An EUV-selected Chromospherically Active Binary System}},
  journal       = {\mnras},
  year          = {1993},
  volume        = {260},
  number        = {1},
  pages         = {132--140},
  doi           = {10.1093/mnras/260.1.132}
}

@article{JimenezEsteban2018,
  author        = {{Jim{\'e}nez-Esteban}, F. M. and {Torres}, S. and {Rebassa-Mansergas}, A. and {Skorobogatov}, G. and {Solano}, E. and {Cantero}, C. and {Rodrigo}, C.},
  title         = {{A white dwarf catalogue from {Gaia}-{DR2} and the {Virtual} {Observatory}}},
  journal       = {\mnras},
  year          = {2018},
  volume        = {480},
  number        = {4},
  pages         = {4505--4518},
  doi           = {10.1093/mnras/sty2120}
}

@article{JustesenAlbrecht2021,
  author        = {{Justesen}, Anders B. and {Albrecht}, Simon},
  title         = {{Temperature and Distance Dependence of Tidal Circularization in Close Binaries: A Catalog of Eclipsing Binaries in the Southern Hemisphere Observed by the {TESS} Satellite}},
  journal       = {\apj},
  year          = {2021},
  volume        = {912},
  number        = {2},
  pages         = {123},
  doi           = {10.3847/1538-4357/abefcd}
}

@article{Kalirai2008,
  author        = {{Kalirai}, J. S. and {Hansen}, B. M. S. and {Kelson}, D. D. and {Reitzel}, D. B. and {Rich}, R. M. and {Richer}, H. B.},
  title         = {{The Initial-Final Mass Relation: Direct Constraints at the Low-Mass End}},
  journal       = {\apj},
  year          = {2008},
  volume        = {676},
  number        = {1},
  pages         = {594--609},
  doi           = {10.1086/527028}
}

@article{Kawaler1988,
  author        = {{Kawaler}, S. D.},
  title         = {{Angular Momentum Loss in Low-Mass Stars}},
  journal       = {\apj},
  year          = {1988},
  volume        = {333},
  pages         = {236--247},
  doi           = {10.1086/166740}
}

@article{Kiman2021,
  author        = {{Kiman}, Rocio and {Faherty}, Jacqueline K. and {Cruz}, Kelle L. and {Gagn{\'e}}, Jonathan and {Angus}, Ruth and {Schmidt}, Sarah J. and {Mann}, Andrew W. and {Bardalez Gagliuffi}, Daniella C. and {Rice}, Emily},
  title         = {{Calibration of the {H$\alpha$} Age--Activity Relation for {M} Dwarfs}},
  journal       = {\aj},
  year          = {2021},
  volume        = {161},
  number        = {6},
  pages         = {277},
  doi           = {10.3847/1538-3881/abf561}
}

@article{Kiman2022,
  author        = {{Kiman}, Rocio and {Xu}, Siyi and {Faherty}, Jacqueline K. and {Gagn{\'e}}, Jonathan and {Angus}, Ruth and {Brandt}, Timothy D. and {Casewell}, Sarah L. and {Cruz}, Kelle L.},
  title         = {{wdwarfdate: A Python Package to Derive Bayesian Ages of White Dwarfs}},
  journal       = {\aj},
  year          = {2022},
  volume        = {164},
  number        = {2},
  pages         = {62},
  doi           = {10.3847/1538-3881/ac7788},
  eprint        = {2206.05388},
  archivePrefix = {arXiv}
}

@article{Kiraga2012,
  author        = {{Kiraga}, M.},
  title         = {{{ASAS} Photometry of {ROSAT} Sources. {I}. Periodic Variable Stars Coincident with Bright Sources from the {ROSAT} All Sky Survey}},
  journal       = {\actaa},
  year          = {2012},
  volume        = {62},
  pages         = {67},
  eprint        = {1204.3825},
  archivePrefix = {arXiv}
}

@article{Kraus2009,
  author        = {{Kraus}, Adam L. and {Hillenbrand}, Lynne A.},
  title         = {{The Coevality of Young Binary Systems}},
  journal       = {\apj},
  year          = {2009},
  volume        = {704},
  number        = {1},
  pages         = {531--547},
  doi           = {10.1088/0004-637X/704/1/531}
}

@article{Lacy1977,
  author        = {{Lacy}, C. H.},
  title         = {{Absolute dimensions and masses of the remarkable spotted {dM4e} eclipsing binary flare star {CM} {Draconis}}},
  journal       = {\apj},
  year          = {1977},
  volume        = {218},
  pages         = {444},
  doi           = {10.1086/155698}
}

@article{Lada2003,
  author        = {{Lada}, Charles J. and {Lada}, Elizabeth A.},
  title         = {{Embedded Clusters in Molecular Clouds}},
  journal       = {\araa},
  year          = {2003},
  volume        = {41},
  pages         = {57--115},
  doi           = {10.1146/annurev.astro.41.011802.094844}
}

@misc{Lindegren2018RUWE,
  author        = {{Lindegren}, L.},
  title         = {{Re-normalising the astrometric chi-square in {Gaia} {DR2}}},
  howpublished  = {{Gaia} Data Processing and Analysis Consortium technical note GAIA-C3-TN-LU-LL-124-01},
  year          = {2018}
}

@article{Lindegren2021,
  author        = {{Lindegren}, L. and {Klioner}, S. A. and {Hern{\'a}ndez}, J. and {Bombrun}, A. and {Ramos-Lerate}, M. and {Steidelm{\"u}ller}, H. and {Bastian}, U. and {Biermann}, M. and {de Torres}, A. and {Gerlach}, E. and {Geyer}, R. and {Hilger}, T. and {Hobbs}, D. and {Lammers}, U. and {McMillan}, P. J. and others},
  title         = {{{Gaia} Early Data Release 3: The astrometric solution}},
  journal       = {\aap},
  year          = {2021},
  volume        = {649},
  pages         = {A2},
  doi           = {10.1051/0004-6361/202039709}
}

@article{Lomb1976,
  author        = {{Lomb}, N. R.},
  title         = {{Least-squares frequency analysis of unequally spaced data}},
  journal       = {\apss},
  year          = {1976},
  volume        = {39},
  number        = {2},
  pages         = {447--462},
  doi           = {10.1007/BF00648343}
}

@article{Mamajek2008,
  author        = {{Mamajek}, Eric E. and {Hillenbrand}, Lynne A.},
  title         = {{Improved Age Estimation for Solar-Type {Dwarfs} Using Activity-Rotation Diagnostics}},
  journal       = {\apj},
  year          = {2008},
  volume        = {687},
  number        = {2},
  pages         = {1264--1293},
  doi           = {10.1086/591785}
}

@article{Martin2024,
  author        = {{Martin}, David V. and {Sethi}, Ritika and {Armitage}, Tayt and {Gilbert}, Gregory J. and {Rodr{\'\i}guez Mart{\'\i}nez}, Romy and {Gilbert}, Emily A.},
  title         = {{The benchmark {M} dwarf eclipsing binary {CM} {Draconis} with {TESS}: spots, flares, and ultra-precise parameters}},
  journal       = {\mnras},
  year          = {2024},
  volume        = {528},
  number        = {1},
  pages         = {963--975},
  doi           = {10.1093/mnras/stae015}
}

@article{Masci2019,
  author        = {{Masci}, Frank J. and {Laher}, Russ R. and {Rusholme}, Ben and {Shupe}, David L. and {Groom}, Steve and {Surace}, Jason and {Jackson}, Ed and {Monkewitz}, Serge and {Beck}, Robert and {Flynn}, Dave and {Terek}, Scott and {Landry}, Walter and {Hacopians}, Eugean and {Desai}, Varun and {Howell}, Justin and {Brooke}, Thomas and {Imel}, David and {Wachter}, Stefanie and {Ye}, Q. Z. and {Lin}, H. W. and {Cenko}, S. B. and {Cunningham}, V. and {Rebbapragada}, U. and {Bue}, Brian and {Miller}, Adam A. and {Mahabal}, Ashish and {Bellm}, Eric C. and {Patterson}, Maria T. and {Juri{\'c}}, Mario and {Golkhou}, V. Zach and {Ofek}, Eran O. and {Walters}, Richard and {Graham}, Matthew J. and {Kasliwal}, Mansi M. and {Dekany}, Richard and {Kupfer}, Thomas and {Burdge}, Kevin and {Cannella}, Christopher B. and {Barlow}, Thomas and {Van Sistine}, Angela and {Giomi}, Matthew and {Fremling}, Christoffer and {Blagorodnova}, Nadejda and {Levitan}, David and {Riddle}, Reed and {Smith}, Roger M. and {Helou}, George and {Prince}, Thomas A. and {Kulkarni}, Shrinivas R.},
  title         = {{The Zwicky Transient Facility: Data Processing, Products, and Archive}},
  journal       = {\pasp},
  year          = {2019},
  volume        = {131},
  number        = {995},
  pages         = {018003},
  doi           = {10.1088/1538-3873/aae8ac},
  eprint        = {1902.01872},
  archivePrefix = {arXiv}
}

@article{Mathieu2004,
  author        = {{Mathieu}, Robert D. and {Meibom}, S{\o}ren and {Dolan}, Christopher J.},
  title         = {{WIYN Open Cluster Study. XVIII. The Tidal Circularization Cutoff Period of the Old Open Cluster NGC 188}},
  journal       = {\apjl},
  year          = {2004},
  volume        = {602},
  number        = {2},
  pages         = {L121--L123},
  doi           = {10.1086/382686},
  eprint        = {astro-ph/0401582},
  archivePrefix = {arXiv}
}

@article{MathieuMazeh1988,
  author        = {{Mathieu}, Robert D. and {Mazeh}, Tsevi},
  title         = {{The Circularized Binaries in Open Clusters: A New Clock for Age Determination}},
  journal       = {\apj},
  year          = {1988},
  volume        = {326},
  pages         = {256}
}

@article{Meibom2006,
  author        = {{Meibom}, S{\o}ren and {Mathieu}, Robert D. and {Stassun}, Keivan G.},
  title         = {{An Observational Study of Tidal Synchronization in Solar-Type Binary Stars in the Open Clusters {M35} and {M34}}},
  journal       = {\apj},
  year          = {2006},
  volume        = {653},
  number        = {1},
  pages         = {621--635},
  doi           = {10.1086/508252}
}

@article{MeibomMathieu2005,
  author        = {{Meibom}, S{\o}ren and {Mathieu}, Robert D.},
  title         = {{A Robust Measure of Tidal Circularization in Coeval Binary Populations: The Solar-Type Spectroscopic Binary Population in the Open Cluster {M35}}},
  journal       = {\apj},
  year          = {2005},
  volume        = {620},
  number        = {2},
  pages         = {970--983},
  doi           = {10.1086/427082}
}

@article{Milliman2014,
  author        = {{Milliman}, Katelyn E. and {Mathieu}, Robert D. and {Geller}, Aaron M. and {Gosnell}, Natalie M. and {Meibom}, S{\o}ren and {Platais}, Imants},
  title         = {{WIYN Open Cluster Study. LX. Spectroscopic Binary Orbits in NGC 6819}},
  journal       = {\aj},
  year          = {2014},
  volume        = {148},
  number        = {2},
  pages         = {38},
  doi           = {10.1088/0004-6256/148/2/38},
  eprint        = {1408.0239},
  archivePrefix = {arXiv}
}

@article{Morales2009,
  author        = {{Morales}, Juan Carlos and {Ribas}, Ignasi and {Jordi}, Carme and {Torres}, Guillermo and {Gallardo}, Jos{\'e} and {Guinan}, Edward F. and {Charbonneau}, David and {Wolf}, Marek and {Latham}, David W. and {Anglada-Escud{\'e}}, Guillem and {Bradstreet}, David H. and {Everett}, Mark E. and {O'Donovan}, Francis T. and {Mandushev}, Georgi and {Mathieu}, Robert D.},
  title         = {{Absolute Properties of the Low-Mass Eclipsing Binary {CM} {Draconis}}},
  journal       = {\apj},
  year          = {2009},
  volume        = {691},
  number        = {2},
  pages         = {1400--1411},
  doi           = {10.1088/0004-637X/691/2/1400}
}

@article{Mowlavi2023,
  author        = {{Mowlavi}, N. and {Holl}, B. and {Lecoeur-Ta{\"\i}bi}, I. and {Barblan}, F. and {Kochoska}, A. and others},
  title         = {{{Gaia} Data Release 3: The first {Gaia} catalogue of eclipsing-binary candidates}},
  journal       = {\aap},
  year          = {2023},
  volume        = {674},
  pages         = {A16},
  doi           = {10.1051/0004-6361/202245330}
}

@article{Newton2016,
  author        = {{Newton}, Elisabeth R. and {Irwin}, Jonathan and {Charbonneau}, David and {Berta-Thompson}, Zachory K. and {Dittmann}, Jason A. and {West}, Andrew A.},
  title         = {{The Rotation and Galactic Kinematics of Mid M Dwarfs in the Solar Neighborhood}},
  journal       = {\apj},
  year          = {2016},
  volume        = {821},
  number        = {2},
  pages         = {93},
  doi           = {10.3847/0004-637X/821/2/93},
  eprint        = {1511.00957},
  archivePrefix = {arXiv}
}

@article{Newton2022,
  author        = {{Newton}, Elisabeth R. and {Rampalli}, Rayna and {Kraus}, Adam L. and {Mann}, Andrew W. and {Curtis}, Jason L. and {Vanderburg}, Andrew and {Krolikowski}, Daniel M. and {Huber}, Daniel and {Petter}, Grayson C. and {Bieryla}, Allyson and others},
  title         = {{TESS Hunt for Young and Maturing Exoplanets (THYME). VII. Membership, Rotation, and Lithium in the Young Cluster Group-X and a New Young Exoplanet}},
  journal       = {\aj},
  year          = {2022},
  volume        = {164},
  number        = {3},
  pages         = {115},
  doi           = {10.3847/1538-3881/ac8154}
}

@ARTICLE{Oddo2026a,
  author  = {{Oddo}, Dominic and {Dragomir}, Diana and {Powell}, Brian P. and {Kostov}, Veselin B. and {Han}, Te},
  title   = {A Catalog of M\&M Eclipsing Binaries with TESS},
  journal = {ApJ},
  year    = 2026,
  volume  = 996,
  number  = 1,
  pages   = {82},
  doi     = {10.3847/1538-4357/ae0c0f}
}

@article{Virtanen2020,
  author  = {Virtanen, Pauli and Gommers, Ralf and Oliphant, Travis E. and Haberland, Matt and Reddy, Tyler and others},
  title   = {{SciPy 1.0: fundamental algorithms for scientific computing in Python}},
  journal = {Nature Methods},
  year    = {2020},
  volume  = {17},
  number  = {3},
  pages   = {261--272},
  doi     = {10.1038/s41592-019-0686-2}
}

@article{Rauer2025,
  author  = {Rauer, H. and Aerts, C. and Cabrera, J. and others},
  title   = {{The PLATO mission}},
  journal = {Experimental Astronomy},
  year    = {2025},
  volume  = {59},
  number  = {3},
  pages   = {26},
  doi     = {10.1007/s10686-025-09985-9}
}

@article{deAlmeida2020,
  author  = {{de Almeida}, L. and Anthony, F. and {Carolina Mattiuci}, A. and others},
  title   = {{Optimized cutting off transit algorithm to study stellar rotation from PLATO mission light curves}},
  journal = {Experimental Astronomy},
  year    = {2020},
  volume  = {50},
  number  = {1},
  pages   = {73--90},
  doi     = {10.1007/s10686-020-09664-x}
}

@inproceedings{GarciaMejia2020,
  author    = {{Garc{\'i}a-Mej{\'i}a}, Juliana and Charbonneau, David and Fabricant, Daniel G. and Irwin, Jonathan and Fata, Robert G. and Zajac, Joe and Doherty, Peter E.},
  title     = {{The Tierras Observatory: An ultra-precise photometer to characterize nearby terrestrial exoplanets}},
  booktitle = {Ground-based and Airborne Telescopes VIII},
  editor    = {Marshall, Heather K. and Spyromilio, Jason and Usuda, Tomonori},
  series    = {Society of Photo-Optical Instrumentation Engineers (SPIE) Conference Series},
  volume    = {11445},
  pages     = {114457R},
  year      = {2020},
  month     = dec,
  publisher = {SPIE},
  doi       = {10.1117/12.2561467}
}

@ARTICLE{Cropper2018,
  author  = {{Cropper}, M. and {Katz}, D. and {Sartoretti}, P. and {Prusti}, T. and {de Bruijne}, J.~H.~J. and {Chassat}, F. and {Charvet}, P. and {Boyadjian}, J. and {Perryman}, M. and {Sarri}, G. and {Gare}, P. and {Erdmann}, M. and others},
  title   = {Gaia Data Release 2. Gaia Radial Velocity Spectrometer},
  journal = {A\&A},
  year    = 2018,
  volume  = 616,
  pages   = {A5},
  doi     = {10.1051/0004-6361/201832763}
}

@ARTICLE{Davenport2015,
  author  = {{Davenport}, James R.~A. and {Hebb}, Leslie and {Hawley}, Suzanne L.},
  title   = {Detecting Differential Rotation and Starspot Evolution on the M Dwarf GJ 1243 with Kepler},
  journal = {ApJ},
  year    = 2015,
  volume  = 806,
  number  = 2,
  pages   = {212},
  doi     = {10.1088/0004-637X/806/2/212}
}

@ARTICLE{Oddo2026b,
  author        = {{Oddo}, Dominic and {Dragomir}, Diana and {Martin}, David V. and {Tubthong}, Wata and {Han}, Te},
  title         = {The Occurrence of Circumbinary Planets Around TESS M-dwarf Eclipsing Binaries},
  journal       = {arXiv e-prints},
  year          = 2026,
  eprint        = {2610.22625},
  archivePrefix = {arXiv},
  primaryClass  = {astro-ph.EP}
}

@article{Pass2022,
  author        = {{Pass}, Emily K. and {Charbonneau}, David and {Irwin}, Jonathan M. and {Winters}, Jennifer G.},
  title         = {{Constraints on the Spindown of Fully Convective {M} Dwarfs Using Wide Field Binaries}},
  journal       = {\apj},
  year          = {2022},
  volume        = {936},
  number        = {2},
  pages         = {109},
  doi           = {10.3847/1538-4357/ac7da8}
}

@article{PassCharbonneau2023,
  author        = {{Pass}, Emily K. and {Charbonneau}, David},
  title         = {{G 68-34: A Double-lined M-dwarf Eclipsing Binary in a Hierarchical Triple System}},
  journal       = {\apj},
  year          = {2023},
  volume        = {949},
  number        = {2},
  pages         = {37},
  doi           = {10.3847/1538-4357/accadf}
}

@article{Pecaut2013,
  author        = {{Pecaut}, Mark J. and {Mamajek}, Eric E.},
  title         = {{Intrinsic Colors, Temperatures, and Bolometric Corrections of Pre-main-sequence Stars}},
  journal       = {\apjs},
  year          = {2013},
  volume        = {208},
  number        = {1},
  pages         = {9},
  doi           = {10.1088/0067-0049/208/1/9},
  eprint        = {1307.2657},
  archivePrefix = {arXiv}
}

@article{Popinchalk2021,
  author        = {{Popinchalk}, Mark and {Faherty}, Jacqueline K. and {Kiman}, Rocio and {Gagn{\'e}}, Jonathan and {Curtis}, Jason L. and {Angus}, Ruth and {Cruz}, Kelle L. and {Rice}, Emily L.},
  title         = {{Evaluating Rotation Periods of {M} {Dwarfs} across the Ages}},
  journal       = {\apj},
  year          = {2021},
  volume        = {916},
  number        = {2},
  pages         = {77},
  doi           = {10.3847/1538-4357/ac0444}
}

@article{Pratt2026,
  author        = {{Pratt}, V. and {Reeves}, J. R. and {Martin}, D. V. and {Zhang}, A. B. and {Korkus}, A. and {Edelman}, S.},
  title         = {{Evidence for Sympathetic Flaring in TESS Data}},
  journal       = {\apj},
  year          = {2026},
  volume        = {1001},
  number        = {2},
  pages         = {171},
  doi           = {10.3847/1538-4357/ae5804},
  eprint        = {2602.20311},
  archivePrefix = {arXiv}
}

@article{PriceWhelanGoodman2018,
  author        = {{Price-Whelan}, Adrian M. and {Goodman}, Jeremy},
  title         = {{Binary Companions of Evolved Stars in {APOGEE} {DR14}: Orbital Circularization}},
  journal       = {\apj},
  year          = {2018},
  volume        = {867},
  number        = {1},
  pages         = {5},
  doi           = {10.3847/1538-4357/aae264}
}

@article{Qiu2021,
  author        = {{Qiu}, Dan and {Tian}, Hai-Jun and {Wang}, Xi-Dong and {Nie}, Jia-Lu and {von Hippel}, Ted and {Liu}, Gao-Chao and {Fouesneau}, Morgan and {Rix}, Hans-Walter},
  title         = {{Precise Ages of Field Stars from White Dwarf Companions in Gaia DR2}},
  journal       = {\apjs},
  year          = {2021},
  volume        = {253},
  number        = {2},
  pages         = {58},
  doi           = {10.3847/1538-4365/abe468},
  eprint        = {2012.04890},
  archivePrefix = {arXiv}
}

@article{Raddi2022,
  author        = {{Raddi}, R. and {Torres}, S. and {Rebassa-Mansergas}, A. and {Maldonado}, J. and {Camisassa}, M. E. and {Koester}, D. and {Gentile Fusillo}, N. P. and {Tremblay}, P.-E. and {Dimpel}, M. and {Heber}, U. and {Cunningham}, T. and {Ren}, J.-J.},
  title         = {{Kinematic properties of white dwarfs: Galactic orbital parameters and age-velocity dispersion relation}},
  journal       = {\aap},
  year          = {2022},
  volume        = {658},
  pages         = {A22},
  doi           = {10.1051/0004-6361/202141837},
  eprint        = {2111.01145},
  archivePrefix = {arXiv}
}

@article{RebassaMansergas2023,
  author        = {{Rebassa-Mansergas}, A. and {Maldonado}, J. and {Raddi}, R. and {Torres}, S. and {Hoskin}, M. and {Cunningham}, T. and {Hollands}, M. A. and {Ren}, J. and {G{\"a}nsicke}, B. T. and {Tremblay}, P.-E. and {Camisassa}, M.},
  title         = {{Main-sequence companions to white dwarfs -- {II}. The age--activity--rotation relation from a sample of {Gaia} common proper motion pairs}},
  journal       = {\mnras},
  year          = {2023},
  volume        = {526},
  number        = {3},
  pages         = {4787--4800},
  doi           = {10.1093/mnras/stad3050}
}

@article{Scargle1982,
  author        = {{Scargle}, J. D.},
  title         = {{Studies in astronomical time series analysis. II. Statistical aspects of spectral analysis of unevenly spaced data}},
  journal       = {\apj},
  year          = {1982},
  volume        = {263},
  pages         = {835--853},
  doi           = {10.1086/160554}
}

@article{Schneider2019,
  author        = {{Schneider}, Adam C. and {Shkolnik}, Evgenya L. and {Allers}, Katelyn N. and {Kraus}, Adam L. and {Liu}, Michael C. and {Weinberger}, Alycia J. and {Flagg}, Laura},
  title         = {{{ACRONYM}. {III}. Radial Velocities for 336 Candidate Young Low-mass Stars in the Solar Neighborhood, Including 77 Newly Confirmed Young Moving Group Members}},
  journal       = {\aj},
  year          = {2019},
  volume        = {157},
  number        = {6},
  pages         = {234},
  doi           = {10.3847/1538-3881/ab1a26}
}

@article{Sethi2026,
  author        = {{Sethi}, Ritika and {Martin}, David V. and {Barker}, Adrian and {Maxted}, Pierre F. L. and {Triaud}, Amaury H. M. J. and {Kunovac}, Vedad and {Tubthong}, Wata and {Duck}, Alison and {Bouchy}, Fran{\c{c}}ois and {Udry}, St{\'e}phane},
  title         = {{{EBLM} {XVII} -- Tidal Synchronization and Circularization in Tight Stellar Binaries}},
  journal       = {arXiv e-prints},
  year          = {2026},
  pages         = {arXiv:2603.04554},
  eprint        = {2603.04554},
  archivePrefix = {arXiv}
}

@article{Silvestri2005,
  author        = {{Silvestri}, Nicole M. and {Hawley}, Suzanne L. and {Oswalt}, Terry D.},
  title         = {{The Chromospheric Activity and Ages of M Dwarf Stars in Wide Binary Systems}},
  journal       = {\aj},
  year          = {2005},
  volume        = {129},
  number        = {5},
  pages         = {2428--2450},
  doi           = {10.1086/429593}
}

@article{Simonian2019,
  author        = {{Simonian}, Gregory V. A. and {Pinsonneault}, Marc H. and {Terndrup}, Donald M.},
  title         = {{Rapid Rotation in the {Kepler} Field: Not a Single Star Phenomenon}},
  journal       = {\apj},
  year          = {2019},
  volume        = {871},
  number        = {2},
  pages         = {174},
  doi           = {10.3847/1538-4357/aaf97c},
  eprint        = {1809.02141},
  archivePrefix = {arXiv}
}

@article{Skumanich1972,
  author        = {{Skumanich}, A.},
  title         = {{Time Scales for {CA} {II} Emission Decay, Rotational Braking, and Lithium Depletion}},
  journal       = {\apj},
  year          = {1972},
  volume        = {171},
  pages         = {565--567},
  doi           = {10.1086/151310}
}

@article{Smart2021,
  author        = {{Gaia Collaboration} and {Smart}, R. L. and {Sarro}, L. M. and {Rybizki}, J. and {Reyl{\'e}}, C. and {Robin}, A. C. and {Hambly}, N. C. and {Abbas}, U. and {Barstow}, M. A. and {de Bruijne}, J. H. J. and {Bucciarelli}, B. and others},
  title         = {{Gaia Early Data Release 3: The Gaia Catalogue of Nearby Stars}},
  journal       = {\aap},
  year          = {2021},
  volume        = {649},
  pages         = {A6},
  doi           = {10.1051/0004-6361/202039498}
}

@article{Soderblom2010,
  author        = {{Soderblom}, David R.},
  title         = {{The Ages of Stars}},
  journal       = {\araa},
  year          = {2010},
  volume        = {48},
  pages         = {581--629},
  doi           = {10.1146/annurev-astro-081309-130806}
}

@article{Spejcher2025,
  author        = {{Spejcher}, Becca and {Martin}, David V. and {Pandina}, Jake and {Zhang}, Andy and {Ammons}, Max and {Tubthong}, Wata and {Triaud}, Amaury and {Sethi}, Ritika and {Vowell}, Noah and {Barker}, Adrian and {Maxted}, Pierre and {Duck}, Alison and {Summers}, Shelby and {Bouchy}, Fran{\c{c}}ois and {Lendl}, Monika and {Marmier}, Maxime and {Tewes}, Malte and {Udry}, St{\'e}phane},
  title         = {{The {EBLM} project -- {XVI}. {Moderate} spin--orbit misalignment of the low-mass eclipsing binary {EBLM} {J0021-16}}},
  journal       = {\mnras},
  year          = {2025},
  volume        = {545},
  number        = {4},
  pages         = {staf2236},
  doi           = {10.1093/mnras/staf2236},
  eprint        = {2509.21517},
  archivePrefix = {arXiv}
}

@article{Spejcher2026,
  author        = {{Spejcher}, Becca and {Martin}, David V. and {Pandina}, Jake and {Zhang}, Andy and {Ammons}, Max and {Tubthong}, Wata and {Triaud}, Amaury and {Sethi}, Ritika and {Vowell}, Noah and {Barker}, Adrian and {Maxted}, Pierre and {Duck}, Alison and {Summers}, Shelby and {Bouchy}, Fran{\c{c}}ois and {Lendl}, Monika and {Marmier}, Maxime and {Megevand}, Vincent and {Pepe}, Francesco and {Tewes}, Malte and {Udry}, St{\'e}phane},
  title         = {{The {EBLM} project -- {XVIII}. {3D} obliquities of five low-mass eclipsing binaries}},
  journal       = {\mnras},
  year          = {2026},
  volume        = {550},
  number        = {4},
  pages         = {stag1334},
  doi           = {10.1093/mnras/stag1334},
  eprint        = {2511.23430},
  archivePrefix = {arXiv}
}

@article{Tokovinin2006,
  author        = {{Tokovinin}, A. and {Thomas}, S. and {Sterzik}, M. and {Udry}, S.},
  title         = {{Tertiary companions to close spectroscopic binaries}},
  journal       = {\aap},
  year          = {2006},
  volume        = {450},
  number        = {2},
  pages         = {681--693},
  doi           = {10.1051/0004-6361:20054427}
}

@article{Triaud2017,
  author        = {{Triaud}, Amaury H. M. J. and {Martin}, David V. and {S{\'e}gransan}, Damien and {Smalley}, Barry and {Maxted}, Pierre F. L. and {Anderson}, David R. and others},
  title         = {{The {EBLM} Project. {IV}. {Spectroscopic} orbits of over 100 eclipsing {M} dwarfs masquerading as transiting hot {Jupiters}}},
  journal       = {\aap},
  year          = {2017},
  volume        = {608},
  pages         = {A129},
  doi           = {10.1051/0004-6361/201730993}
}

@article{Vaccaro2007,
  author        = {{Vaccaro}, T. R. and {Rudkin}, M. and {Kawka}, A. and {Vennes}, S. and {Oswalt}, T. D. and {Silver}, I.},
  title         = {{{LP} 133-373: A New Chromospherically Active Eclipsing {dMe} Binary with a Distant, Cool White Dwarf Companion}},
  journal       = {\apj},
  year          = {2007},
  volume        = {661},
  number        = {2},
  pages         = {1112--1118},
  doi           = {10.1086/517872}
}

@article{VanEylen2016,
  author        = {{Van Eylen}, Vincent and {Winn}, Joshua N. and {Albrecht}, Simon},
  title         = {{Orbital Circularization of Hot and Cool {Kepler} Eclipsing Binaries}},
  journal       = {\apj},
  year          = {2016},
  volume        = {824},
  number        = {1},
  pages         = {15},
  doi           = {10.3847/0004-637X/824/1/15}
}

@article{vanSaders2016,
  author        = {{van Saders}, Jennifer L. and {Ceillier}, Tugdual and {Metcalfe}, Travis S. and {Silva Aguirre}, Victor and {Pinsonneault}, Marc H. and {Garc{\'\i}a}, Rafael A. and {Mathur}, Savita and {Davies}, Guy R.},
  title         = {{Weakened magnetic braking as the origin of anomalously rapid rotation in old field stars}},
  journal       = {\nat},
  year          = {2016},
  volume        = {529},
  pages         = {181--184},
  doi           = {10.1038/nature16168}
}

@article{Wegner1981,
  author        = {{Wegner}, G.},
  title         = {{On the kinematics and ages of wide binaries containing a white dwarf}},
  journal       = {\aj},
  year          = {1981},
  volume        = {86},
  pages         = {264},
  doi           = {10.1086/112883}
}

@article{Wells2025,
  author        = {{Wells}, Tony and {Addison}, B. C. and {Wittenmyer}, R. A. and {Wright}, Duncan J. and {Fairnington}, Tyler R. and {Dittmann}, Jason and others},
  title         = {{The Spin--orbit alignment of two short period eclipsing binary systems}},
  journal       = {\mnras},
  year          = {2025},
  volume        = {542},
  number        = {3},
  pages         = {2269--2291},
  doi           = {10.1093/mnras/staf1355},
  eprint        = {2509.03826},
  archivePrefix = {arXiv}
}

@article{Zahn1977,
  author        = {{Zahn}, J.-P.},
  title         = {{Tidal friction in close binary stars}},
  journal       = {\aap},
  year          = {1977},
  volume        = {57},
  pages         = {383--394}
}

@article{Zahn1989,
  author        = {{Zahn}, J.-P.},
  title         = {{Tidal evolution of close binary stars. {I}. {Revisiting} the theory of the equilibrium tide}},
  journal       = {\aap},
  year          = {1989},
  volume        = {220},
  pages         = {112--116}
}

@article{Zhao2011,
  author        = {{Zhao}, J. K. and {Oswalt}, T. D. and {Rudkin}, M. and {Zhao}, G. and {Chen}, Y. Q.},
  title         = {{The Chromospheric Activity, Age, Metallicity, and Space Motions of 36 Wide Binaries}},
  journal       = {\aj},
  year          = {2011},
  volume        = {141},
  number        = {4},
  pages         = {107},
  doi           = {10.1088/0004-6256/141/4/107},
  eprint        = {1101.3257},
  archivePrefix = {arXiv}
}
\bibliographystyle{sciencemag}

\clearpage 





\end{document}